\documentclass[aps,pre,preprint,groupedaddress,nofootinbib,showkeys]{revtex4-2}

\usepackage{amsmath}
\usepackage{amssymb}
\usepackage{bm}
\usepackage{mathtools}
\usepackage{graphicx}
\usepackage{xcolor}
\usepackage{wrapfig}
\usepackage{epstopdf}
\usepackage{mathrsfs}
\usepackage{amscd}

\graphicspath{{./}{./pictures/}}

\usepackage[colorlinks=true,
            linkcolor=blue,
            citecolor=blue,
            urlcolor=blue]{hyperref}

\makeatletter
\renewcommand{\paragraph}{%
  \@startsection{paragraph}{4}{\z@}%
  {1.5ex \@plus .5ex \@minus .2ex}%
  {0.7ex}%
  {\normalfont\normalsize\itshape}%
}
\makeatother

\begin{document}

\title{A Geometric Approach to Eulerian Vortex Dynamics: From Aristotelian Material Identity to Vortex-Filament Actions}

\author{Demosthenes Kivotides}

\affiliation{University of Strathclyde, Glasgow, UK}

\date{\today}

\begin{abstract}
We develop a geometric and variational formulation of
Eulerian vortex dynamics that connects the Aristotelian
ontological principle of persistent numerical material
identity with the dynamics and circulation topology
of continuum Euler vortex tubes. For smooth continua,
this principle leads to the material-redesignation
group $\mathrm{Diff}(B)$. Combining the resulting
symmetry with the variational principles of mechanics,
we derive the material momentum equation, while the
Raychaudhuri relation supplies an independent
compatibility equation determining the internal
isochoric field $\Pi$. Their subsequent Eulerian
reductions independently yield the incompressible
Euler momentum equation and the pressure Poisson
equation, respectively. Restricting the Eulerian
Hamiltonian and symplectic structures to line-supported
vorticity, we derive the Hamiltonian--presymplectic
equations of motion for vortex filaments. We then
construct the corresponding reduced action by deriving
the Rasetti--Regge term from a potential for the
filament presymplectic form and the Hamiltonian
contribution from the differential of the regularized
Biot--Savart Hamiltonian. The resulting tangential
reparametrization freedom is traced to the underlying
principle of persistent material identity. We establish
Galilei quasi-invariance of the completed action in
the zero-winding sector of periodic domains. Finally,
we construct continuum Euler vortex tubes as weak
limits of circulation-carrying line-vortex assemblies
and demonstrate their inheritance of the
homology--cohomology circulation topology of the
constituent filaments.
\end{abstract}


\maketitle
\section{Introduction}

The numerical investigation of three-dimensional vortex dynamics relies
extensively on representations of concentrated vorticity by
circulation-carrying filaments and on their nonlocal Biot--Savart
interactions \cite{saffman_vortex_dynamics,leonard_1985,cottet_koumoutsakos}.
Such representations retain important aspects of the physics of inviscid
vortex motion, but a numerical discretization of their equations does not
automatically preserve the Hamiltonian or the underlying geometric
structure. In particular, standard time integrators need not conserve
energy exactly, even when the continuous vortex system does.
This practical difficulty is especially important because numerical
vortex dynamics seeks to reproduce both physical processes, such as
turbulent energy transfer and vortex stretching
\cite{adrianpof,kivotidespof}, and the reconnection-induced topological
evolution of vortex configurations, including the dynamics of vortex
links \cite{kivotidesjfm}. It motivates the construction of
structure-preserving vortex methods and, in turn, a formulation that
makes their Hamiltonian, symplectic, and variational foundations
explicit.

There is also the need to place vortex dynamics within the general
framework of geometric field theory. Vortex dynamics is studied in
classical, quantum, and relativistic fluids, as well as in
field-theoretic descriptions of extended vortex objects
\cite{rasetti_regge,lundregge,penna_spera,horn_nicolis_penco}.
The language of action principles, Hamiltonian geometry, symmetries,
and conservation laws provides a common mathematical setting for
investigating these major formulations of physics, including their
statistical descriptions. Expressing classical Eulerian vortex dynamics
within this framework can therefore provide a foundation for its natural
integration with these fundamental theories, potentially enabling
progress in problems where turbulence plays an essential role, but
the complexity of the underlying physical interactions and the
additional mathematical complexity introduced by quantum or
relativistic effects have hindered theoretical developments.

An additional motivation for such a formulation concerns the
topological characterization of coherent vortex structures in
turbulence \cite{moffat,dubief,kivotidesjfm}. The need to understand
the role of vortex topology in turbulent dynamics has already led
to the development and application of topological methods. These
include classical approaches based on homotopy, homology, and
cohomology, as well as more recent developments in topological data
analysis, such as persistent homology. In this context, the
development of mathematical perspectives that unify the circulation
topology of individual line vortices with that of continuum Euler
vortex tubes is of particular interest. Indeed, the usefulness of
a unified description of incompressible Schr\"odinger and Euler
vortices has already been demonstrated at the level of applications,
where Euler vortex filaments have been represented as bundles of
Schr\"odinger vortices \cite{adrianpof}. This development calls for
a deeper mathematical understanding of the relationships between
these different vortex representations through the identification
of the geometric and topological structures common to their
mathematical descriptions. In particular, we seek to connect the
phase-winding characterization of Schr\"odinger vortices with the
homology--cohomology circulation topology of Euler line vortices,
and to establish how this topology is inherited by continuum Euler
vortex tubes.

Differential geometry, symplectic mechanics, and algebraic topology
provide a natural language for addressing these questions at the
fundamental level demanded by the applications. We are thus led
from the conventional computational and physical descriptions of
vortex dynamics to a geometric and topological formulation of its
underlying structures.

The mathematical foundations relevant to the developments undertaken
in this work have emerged from several complementary research
traditions. Geometric mechanics provides the diffeomorphism-group,
Hamiltonian, and symplectic formulations of ideal-fluid dynamics
\cite{arnold,arnold_khesin,salmon,holm_marsden_ratiu}.
In vortex physics, the Biot--Savart description and the Rasetti--Regge
variational formulation provide corresponding dynamical and
field-theoretic descriptions of circulation-carrying vortex lines
\cite{rasetti_regge,holm_rrdb_2003}. A further perspective is
supplied by the topology of vortices, including the phase-winding
characterization of Schr\"odinger vortices and the
homology--cohomology description of circulation in Eulerian flows
\cite{arnold_khesin,penna_spera,speliotopoulos}.
Our objective is to establish a connected geometric, topological,
and variational structure for Eulerian vortex dynamics through
specific new constructions and results that bridge different
aspects of these mathematical traditions, while preparing
the ground for future implementations in applied vortex dynamics.

The overarching aim of this work is to establish a unified
perspective on Eulerian vortex dynamics that bridges its
geometric and field-theoretic aspects. We now outline the
principal mathematical developments through which this
unity is achieved, following their order in the paper.

The material-redesignation group $\mathrm{Diff}(B)$ is
usually introduced as a standard assumption in continuum
mechanics. Here we investigate whether this familiar
structure can be derived from a more fundamental principle.
Starting from the Aristotelian principle of persistent
numerical material identity, we derive $\mathrm{Diff}(B)$
under the additional assumptions defining a smooth material
continuum. This construction clarifies the conceptual
foundations of material-redesignation symmetry by
distinguishing the fundamental identity principle from
the mathematical structure required for its realization
through diffeomorphisms. In particular, it shows why
persistent material identity can remain meaningful in
material systems for which $\mathrm{Diff}(B)$ is not the
appropriate redesignation group. The resulting perspective
provides a starting point for extending the geometric
formulation to more general classes of material systems.

Building on established geometric and variational approaches
to continuum mechanics
\cite{arnold,arnold_khesin,holm_marsden_ratiu,
marsden_pekarsky_shkoller_west}, we develop the incompressible
material theory from the unrestricted inertial theory,
whose equations describe pressureless matter, or dust.
Incompressibility is introduced by equipping the material
continuum with an additional geometric structure, a
distinguished volume form, and identifying its stabilizer
within the material-redesignation group. To enforce
preservation of this structure, we introduce an internal
material field conjugate to departures from the prescribed
volume. The virtual work of this field supplements the
inertial variational principle and yields the material
momentum equation, identifying how the internal field
acts to enforce incompressible motion. The field itself
is then determined through the kinematics of material
trajectories. Using the Raychaudhuri relation, we derive
the condition under which zero material dilatation is
preserved and combine it with the material momentum
equation to obtain the equation determining the internal
field. Thus, the incompressible theory is completed
entirely in material coordinates before any Eulerian
reduction is performed. The subsequent reduction identifies
the internal material field with pressure and transforms
the completed material equations into the incompressible
Euler momentum equation and the Eulerian pressure Poisson
equation. In particular, the latter follows directly
from the reduction of the Raychaudhuri-based material
compatibility equation, without requiring a separate
derivation from the Eulerian momentum equation. Finally,
we recall the established Hamiltonian--symplectic
formulation of Euler dynamics, expressing its symplectic
structure in a form suitable for subsequent restriction
to line-vortex configurations. This provides the
mathematical starting point for the vortex-filament
construction developed in the following section.

We next derive the mechanics of circulation-carrying line
vortices directly from the Hamiltonian--symplectic formulation
of Euler dynamics. Restricting the Eulerian Hamiltonian and
symplectic structure to line-supported vorticity yields the
regularized Biot--Savart Hamiltonian and a presymplectic
structure on vortex contours. By constructing a potential
for the filament presymplectic form, evaluating it on the
contour velocity, and integrating over time, we obtain
the Rasetti--Regge term. Combining this with the previously
derived Biot--Savart Hamiltonian yields the complete reduced
vortex-filament action, without postulating it independently.
We then demonstrate that the variational equations of this
action reproduce the regularized Biot--Savart vortex dynamics,
up to tangential reparametrizations. The latter
reparametrization freedom is identified with the
material-redesignation symmetry inherited from the
Aristotelian construction. Thus, the degeneracy of the
filament presymplectic form is precisely the manifestation
of this inherited Aristotelian gauge freedom. Furthermore,
a decomposition of the Hamiltonian into local and nonlocal
interactions yields a Magnus--Kutta--Joukowski-type balance
involving the nonlocal induced velocity, while employing
the local-induction approximation for the local contribution
gives the effective vortex line tension. These results
establish a common geometric and variational origin for
several familiar relations of classical vortex dynamics.

We also establish Galilei covariance of the reduced
vortex action in periodic domains. The Kelvin--Helmholtz
theorem, which establishes that vortex lines are advected
by the material motion, suggests that Galilean covariance
of material motion should also carry over to vortex
dynamics. However, demonstrating this covariance at the
level of the reduced action in periodic domains introduces
additional complications. In particular, the ordinary
Euclidean vortex impulse is not generally well defined
for periodic filaments with nonzero winding, necessitating
a restriction to the zero-winding sector. Within this
sector, we demonstrate that the spatially uniform
velocity mode and its coupling to vortex impulse are
essential for Galilei quasi-invariance of the completed
reduced action: the coupling cancels the non-endpoint
contribution generated by a Galilean boost of the
Rasetti--Regge term. The resulting action changes only
by a temporal endpoint term, and its variational
equations are consequently Galilei invariant.

The preceding developments have focused on the dynamics
of circulation-carrying line vortices. Such a description
is appropriate for core-unresolved Schr\"odinger vortices
and idealized singular vortex filaments in incompressible
Euler dynamics. In turbulent Navier--Stokes flows, however,
coherent vorticity concentrations frequently take the form
of finite-core vortex tubes. The finite-core structure of
these tubes is central to the physics of vortex stretching,
which involves increasing vortex-filament length, transverse
contraction, and vorticity amplification. Moreover, the core
dynamics can involve more complex phenomena, including core
torsion and partial sheetification, whereby vortex cores
flatten into sheet-like structures. To provide a foundation
for investigating these phenomena within our geometric
framework, we construct effective continuum vortex tubes
as weak limits of increasingly refined assemblies of
circulation-carrying line vortices with fixed total
circulation. We demonstrate that this continuum construction
is compatible with the regularization of their dynamical
interactions. We then establish that the resulting continuum
tubes inherit the homology--cohomology circulation topology
of their constituent line vortices. Specifically, their
circulation is characterized by the pairing between the
homology class of a closed contour surrounding the complete
cross-section of the vortex tube and the cohomology class
of the Eulerian velocity one-form in the region outside
the vortex core. This construction therefore provides
a common topological description of singular line vortices
and finite-core continuum vortex tubes, and offers a
theoretical basis for developing cohomological methods
for the detection and characterization of coherent
vortex structures in numerical calculations and
experimental investigations of turbulence.

\section{Aristotelian material identity symmetry}
\label{app:material_identity}

The purpose of this section is to investigate the
fundamental origin of the material-redesignation group
$\mathrm{Diff}(B)$. We show that this question can be
addressed entirely within the Aristotelian framework,
without requiring the full Bargmann space-time structure
of massive nonrelativistic mechanics. We begin with the
Aristotelian material continuum, characterized by the
conserved currents associated with Aristotelian
space-time symmetries, and introduce the Aristotelian
principle of persistent numerical material identity
through motion. We establish how these ingredients
give rise to the material-redesignation structure
$\mathrm{Diff}(B)$. Galilean space-time kinematics
and the mass structure associated with the Bargmann
extension enter subsequently in the development
of the mechanical theory.

\subsection{Persistent material identity: ontology and logical articulation}

We begin with the ontological ingredient.  Aristotle states in the
\textit{Categories} (\textit{Cat.}~5, 4a10--21) that a substance can
remain ``numerically one and the same'' through change
\cite{AristotleCategories}.  In the \textit{Physics}
(\textit{Phys.}~I.7, 190a13--21), the corresponding principle enters his
analysis of becoming through the persistence of an underlying material
substrate which remains ``one numerically''
\cite{AristotlePhysics}.  In the mechanical setting considered here,
change is specifically motion.  The statement therefore becomes: one
and the same material entity persists through time while its spatial
state changes.  Questions concerning identity and persistence in physical
theory are discussed more generally by French and Krause
\cite{FrenchKrause2006}.

Before introducing either continuum structure or differential geometry,
this ontological statement can be given a bare mathematical expression.
Let \(B\) denote the collection of persistent material identities and let
\(I\) denote the time interval under consideration.  The corresponding
material-event space is
\[
        \mathcal{E}=I\times B .
\]
There is a canonical projection
\[
        \pi_B:\mathcal{E}\longrightarrow B,
        \qquad
        \pi_B(t,a)=a .
\]
For each \(a\in B\), the fibre
\[
        \mathcal{C}_a
        :=
        \pi_B^{-1}(\{a\})
        =
        I\times\{a\}
\]
collects all temporal occurrences of one and the same material entity.
Thus the primitive mathematical content of persistence is already present
in the objects \(I\), \(B\), and \(\mathcal E\), together with the
projection \(\pi_B\): different temporal occurrences may belong to one
numerically identical material entity.

At this stage only the underlying mathematical objects, their elements,
products, maps, and fibres have been introduced.  No logical relation,
topology, smooth structure, metric, measure, or other additional structure
has yet been imposed.  The ontological statement has first been given a
bare mathematical representation before being enriched by the further
structures required below.

Logical structure may now be added to this mathematical ontology.  Define
a relation \(\sim\) on \(\mathcal{E}\) by
\[
        (t,a)\sim(s,a')
        \qquad\Longleftrightarrow\qquad
        \pi_B(t,a)=\pi_B(s,a'),
\]
or equivalently,
\[
        (t,a)\sim(s,a')
        \qquad\Longleftrightarrow\qquad
        a=a'.
\]

\textbf{Lemma (material identity relation).}
The relation \(\sim\) is an equivalence relation whose equivalence
classes are precisely the persistent material histories
\(\mathcal C_a\).

\textit{Proof.}
Reflexivity follows from \(a=a\), symmetry from
\[
        a=a'
        \quad\Longrightarrow\quad
        a'=a,
\]
and transitivity from
\[
        a=a',
        \qquad
        a'=a''
        \quad\Longrightarrow\quad
        a=a''.
\]
Hence two material events are equivalent precisely when they lie in the
same fibre of \(\pi_B\), and therefore belong to one and the same
persistent material identity.
\hfill\(\square\)

The logical relation does not create the identity that it relates.  The
ontological statement precedes it: the fibres of \(\pi_B\) already
represent the persistence of one material entity through its temporal
occurrences.  The equivalence relation is the logical machinery by which
that ontological content is subsequently articulated.

\subsection{The Aristotelian continuum and its modern geometric realization}

We now turn to the second Aristotelian ingredient, which is of a different
kind.  It concerns the nature of the continuum within which material
identity is to be realized.  Aristotle does not deny the existence of
points, but he rejects the construction of a continuum as an aggregate of
indivisible points.  In \textit{Physics}~VI.1 he argues that a continuous
magnitude cannot be composed of points, while in
\textit{Physics}~V.3 points occur as boundaries or limits of continuous
parts \cite{AristotlePhysics}.  Thus the continuum is primary, while its
points are locations or limits within an already continuous object rather
than elementary constituents from which that object is assembled.

For the purposes of continuum mechanics we express this Aristotelian
analysis in modern topological and differential-geometric language.
The material body is represented by endowing \(B\) with the structure of
a smooth manifold.  The smooth manifold is the continuous object; a point
\(a\in B\) is a location within that object.  This does not construe the
material body as an aggregate of independently existing point particles.

The two strands can now be joined.  The same \(B\) that carries the
persistent numerical identities of the ontological construction is given
the smooth-manifold structure representing the material continuum.
Consequently,
\[
        B
        =
        \text{a smooth continuum of persistent material identities}.
\]
A point \(a\in B\) therefore has two inseparable aspects in the material
description: it is a location within the smooth material continuum and it
carries the persistent numerical identity represented by the corresponding
fibre
\[
        \mathcal C_a=I\times\{a\}.
\]

The structure of the construction may therefore be displayed simply as
\[
\begin{array}{c}
\text{persistent numerical identity}
\\[1mm]
\Downarrow
\\[1mm]
\text{material identities }a\in B
\end{array}
\qquad+\qquad
\begin{array}{c}
\text{Aristotelian continuum}
\\[1mm]
\Downarrow
\\[1mm]
\text{smooth-manifold structure on }B
\end{array}
\]
and hence
\[
        B
        =
        \text{a smooth material continuum whose points carry
        persistent identities}.
\]

At this stage nothing further has been placed on the material manifold.
In particular, no distinguished metric, volume form, or matter density
has yet been selected on \(B\).

\subsection{From logical redesignation to \(\mathrm{Diff}(B)\)}

We may now ask what freedom remains in the logical designation of the
persistent material identities within this continuum.  The persistent
identities themselves are physical; their particular logical designations
are not.  A change of designation is therefore admissible only if it
preserves everything that has so far been established.

The first requirement comes from numerical identity.  A redesignation
may neither merge two distinct material identities nor eliminate any
identity from the material body.  It must therefore be a bijection
\[
        \chi:B\longrightarrow B .
\]

The second requirement comes from the continuum.  The material identities
are not elements of an unstructured set but locations in a smooth
continuum.  A redesignation must therefore preserve that smooth structure
in both directions.  Hence \(\chi\) and \(\chi^{-1}\) must both be smooth.

A permissible redesignation is consequently a diffeomorphism of \(B\):
\[
        \chi\in\mathrm{Diff}(B).
\]
The identity redesignation is of this form, the composition of two such
redesignations is again of this form, and every such redesignation has an
inverse of the same form.  The admissible redesignations therefore form
the group
\[
        \mathrm{Diff}(B).
\]

The origin of its two defining properties is transparent:
\[
\begin{array}{c}
\text{persistent numerical identity}
\\[1mm]
\Downarrow
\\[1mm]
\text{bijection},
\end{array}
\qquad\qquad
\begin{array}{c}
\text{smooth material continuum}
\\[1mm]
\Downarrow
\\[1mm]
\text{smooth map with smooth inverse}.
\end{array}
\]
Their combination gives precisely the diffeomorphisms of \(B\).

Thus \(\mathrm{Diff}(B)\) has not been postulated.  It arises from the
simultaneous preservation of persistent material identity and smooth
continuum structure.  Moreover, because no additional material structure
has yet been selected, there is at this stage no further condition that
would reduce this group to a proper subgroup.

At this point \(\mathrm{Diff}(B)\) is the group of admissible material
redesignations.  It remains to show that these redesignations leave the
physical material body unchanged and therefore constitute a symmetry.

\subsection{Material motion and physical invariance}

Within the nonrelativistic spacetime kinematics defined by the Galilean
group, let \(M\) denote the ambient physical-space manifold.  The material
manifold \(B\) and the physical-space manifold \(M\) have different
meanings.  A point of \(B\) carries a persistent material identity within
the material continuum, whereas a point of \(M\) denotes a spatial
location.

A material motion associates each persistent material identity with its
spatial occurrence.  It is therefore represented by a smooth map
\[
        \eta:I\times B\longrightarrow M,
        \qquad
        \eta_t(a):=\eta(t,a).
\]

At a regular time \(t\), the motion must realize in physical space the
same continuum of persistent material identities.  Define
\[
        M_t=\eta_t(B)\subset M
\]
as the instantaneous spatial realization of the material body.

The ontological identity structure first requires that distinct persistent
identities remain distinct under their spatial realization:
\begin{equation}
        a\neq a'
        \qquad\Longrightarrow\qquad
        \eta_t(a)\neq\eta_t(a') .
        \label{eq:app_material_injectivity}
\end{equation}
Thus \(\eta_t\) is injective.  Since
\[
        M_t=\eta_t(B),
\]
it is surjective onto \(M_t\) by definition and hence establishes a
bijection
\[
        \eta_t:B\longrightarrow M_t .
\]

The continuum structure adds the second requirement.  A regular spatial
realization of the same smooth material continuum must preserve its smooth
structure in both directions.  Hence both \(\eta_t\) and
\(\eta_t^{-1}\) are smooth, and therefore
\begin{equation}
        \eta_t:B\xrightarrow{\;\sim\;}M_t
        \label{eq:app_material_diffeomorphism}
\end{equation}
is a diffeomorphism.

Again the two requirements retain their distinct origins: bijectivity
expresses preservation of persistent numerical identity, while smoothness
and smooth invertibility express preservation of the continuum structure.
Failure of either condition marks a breakdown of the regular
material-continuum description.

For each \(a\in B\), the abstract persistent history
\[
        \mathcal C_a=I\times\{a\}
\]
is realized by the motion as the spacetime trajectory
\[
        \gamma_a(t)
        =
        \bigl(t,\eta_t(a)\bigr).
\]
The union of these trajectories forms the material world tube
\[
        W_\eta
        =
        \left\{
        \bigl(t,\eta_t(a)\bigr):
        t\in I,\ a\in B
        \right\}
        \subset I\times M .
\]

We may now test the physical effect of the redesignation group already
derived.  For
\[
        \chi\in\mathrm{Diff}(B),
\]
the redesigned representation of the motion is
\[
        \eta_t
        \longmapsto
        \eta_t\circ\chi .
\]

Because \(\chi\) is bijective,
\[
        a=a'
        \qquad\Longleftrightarrow\qquad
        \chi(a)=\chi(a'),
\]
so the redesignation preserves the identity structure.  Moreover,
\[
        \chi(B)=B,
\]
and therefore
\[
        (\eta_t\circ\chi)(B)
        =
        \eta_t(\chi(B))
        =
        \eta_t(B)
        =
        M_t .
\]
The instantaneous physical material body is thus unchanged.

For a time-independent redesignation,
\[
        W_{\eta\circ\chi}
        =
        W_\eta ,
\]
so the complete spacetime world tube is also unchanged.  The
transformation alters the logical designation of the persistent material
identities but not the physical material body represented by the motion.

The complete argument can therefore be read as
\[
\boxed{
\begin{array}{c}
\text{persistent numerical identity}
\\[1mm]
\Downarrow
\\[1mm]
\text{logical identification of persistent material histories}
\\[3mm]
+\quad
\text{smooth material continuum}
\\[3mm]
\Downarrow
\\[1mm]
\text{bijective and smoothly invertible redesignations}
\\[3mm]
\Downarrow
\\[1mm]
\mathrm{Diff}(B)
\\[3mm]
\Downarrow
\\[1mm]
M_t\ \text{and}\ W_\eta\ \text{unchanged}
\\[3mm]
\Downarrow
\\[1mm]
\mathrm{Diff}(B)
\text{ is the material-identity symmetry group}.
\end{array}}
\]

We have therefore reached the promised result.  The diffeomorphism group
was obtained by combining the Aristotelian ontological identity structure
with the modern smooth-manifold realization of the Aristotelian
continuum.  Its action has then been shown to leave the physical
realization of the material body unchanged.  Accordingly it is a symmetry
of the material description.

\textbf{Theorem (Aristotelian material identity symmetry).}
For a smooth material continuum whose points carry persistent numerical
material identity, and before any additional material structure is
selected, the smooth material-redesignation symmetry group is
\[
        \mathrm{Diff}(B).
\]
It acts on material motions according to
\[
        \eta_t\longmapsto\eta_t\circ\chi,
        \qquad
        \chi\in\mathrm{Diff}(B).
\]

\textit{Proof.}
Persistent numerical identity requires any admissible redesignation to be
a bijection of \(B\).  The smooth-continuum structure requires that the
redesignation and its inverse be smooth.  Hence the admissible
redesignations are precisely the elements of
\(\mathrm{Diff}(B)\).  Their right action on the material motion preserves
the material-identity relation and the spatial realization
\(M_t=\eta_t(B)\); for a time-independent redesignation it also preserves
the material world tube \(W_\eta\).  The redesignation therefore changes
only the logical designation of persistent material identities and not
the represented physical material body.
\hfill\(\square\)

\subsection{Kinematic character and localization}

The construction is entirely kinematic. Persistence of material identity
does not determine a law of motion, and neither does its redesignation
symmetry. A dynamical theory requires an additional variational
specification.

The symmetry above is global when a single time-independent
\(\chi\in\mathrm{Diff}(B)\) is used throughout the motion. As an additional
kinematic choice, following the gauge principle one may localize the
redesignation freedom by allowing
\[
        \chi\longrightarrow\chi_t .
\]
Comparison of material designations at different times then requires the
corresponding connection structure. This localization still supplies no law
of motion: it organizes the time-dependent redesignation freedom of the
material description. 
Section~\ref{app:euler_geometry} develops this localized structure together
with the independent variational input required for the mechanics.

\subsection{Generality of the material-identity principle}

An important consequence of the preceding construction is
that persistent numerical material identity is more general
than its realization through the diffeomorphism group
$\mathrm{Diff}(B)$. The latter follows only after the
additional assumption that the material body possesses
the structure of a smooth manifold. The Aristotelian
identity principle itself does not require this structure.

For example, persistent material identity remains meaningful
in granular materials, where individual grains retain their
material identity, while their redesignations are represented
by permutations rather than smooth diffeomorphisms.
Similarly, in material systems described by fields on
networks or graphs, persistent material identity remains
meaningful, although the underlying material space need
not possess the smooth-manifold structure required for
the ordinary $\mathrm{Diff}(B)$ formulation.

The present derivation therefore separates the fundamental
principle of material identity from its particular
mathematical realization in smooth continuum mechanics.
This distinction clarifies the conceptual foundations
of material-redesignation symmetry and provides a starting
point for extending the construction to other classes
of material systems.

We now return to the smooth material-continuum setting
and introduce the additional geometric structure required
for incompressibility: a distinguished material volume
form $\mu_B$. The next section examines its relation
to material-redesignation symmetry and develops the
corresponding variational mechanics of incompressible
Euler flow.

\section{From material gauge symmetry to incompressible Euler dynamics}
\label{app:euler_geometry}

The purpose of this section is to develop a geometric,
gauge-theoretic derivation of incompressible Euler
dynamics. We first introduce an additional geometric
structure on the material manifold, namely a distinguished
volume form, whose preservation characterizes
incompressibility. We then formulate the mechanics
at the level of material trajectories, introducing
a volume-dependent potential energy in the compressible
action to motivate its singular incompressible limit.
Variation of the incompressible material action yields
the material momentum equation, while the Raychaudhuri
relation supplies an independent compatibility equation
for the internal field conjugate to volume changes.
Only after completing the material mechanics do we
perform the Eulerian reduction, recovering the Euler
momentum equation and the pressure Poisson equation.

The central point is that incompressibility does not replace or reduce the
Aristotelian material-identity symmetry
\[
        G=\operatorname{Diff}(B).
\]
That group remains the full freedom to redesignate persistent material
identities.  Incompressibility enters only after additional material
structure has been selected, namely a distinguished material volume form
\[
        \mu_B .
\]
Once this structure is held fixed, the transformations preserving it form
its stabilizer inside the full identity group:
\begin{equation}
        H
        =
        \operatorname{Stab}_{G}(\mu_B)
        =
        \operatorname{SDiff}(B,\mu_B).
        \label{eq:app_stabilizer_definition}
\end{equation}
Thus \(\operatorname{SDiff}(B,\mu_B)\) is not taken as a more fundamental
replacement for \(\operatorname{Diff}(B)\).  It arises as the subgroup of
the full material-identity symmetry that preserves the additional
isochoric structure.

This gives the basic organization
\[
\boxed{
\begin{array}{c}
\text{persistent material identity}
\\
\Downarrow
\\
G=\operatorname{Diff}(B)
\\[2mm]
+\ \text{material volume structure }\mu_B
\\
\Downarrow
\\
H=\operatorname{Stab}_{G}(\mu_B)
=
\operatorname{SDiff}(B,\mu_B)
\\
\Downarrow
\\
\text{isochoric constrained mechanics}
\\
\Downarrow
\\
\text{incompressible Euler}.
\end{array}}
\]

Under the usual regularity and fixed-total-volume assumptions, the orbit
of \(\mu_B\) under \(G\) carries the familiar homogeneous-space
description
\[
        {\cal O}_{\mu_B}
        \simeq
        \frac{\operatorname{Diff}(B)}
        {\operatorname{SDiff}(B,\mu_B)},
\]
which is the standard diffeomorphism-group geometry underlying the
description of densities and volume forms
\cite{arnold,arnold_khesin,holm_marsden_ratiu}.

The same line of thought will also be used to organize the role of
pressure.  The standard ingredients remain unchanged, but they will be
kept logically distinct:
\[
\boxed{
\begin{array}{c}
\text{volume-preserving constraint geometry}
\\
\Downarrow
\\
\text{admissible and normal directions}
\\
\Downarrow
\\
\text{constrained variation}
\\
\Downarrow
\\
\text{pressure as normal reaction}
\\
\Downarrow
\\
\text{material congruence compatibility}
\\
\Downarrow
\\
\text{local equation fixing the reaction}.
\end{array}}
\]
In particular, pressure will not be identified with the curvature of a
material connection.  It retains its standard mechanical meaning as the
reaction enforcing the isochoric constraint.  The geometric construction
below identifies the direction of this reaction, while the material
congruence identity supplies its local compatibility condition.

\subsection{Mechanical action and Aristotelian material covariance}

The purpose of this subsection is to pass from the material kinematics
established above to the retained mechanical dynamics, and then to require
that this dynamics respect the localized Aristotelian material-identity
symmetry.  We select the massive nonrelativistic mechanical sector and
retain only the material, or convective, contribution to the field inertia.
Density-gradient inertia and material interaction energies are omitted, so
the action considered here is deliberately not the most general field
action compatible with the same spacetime and matter symmetries.

The massive nonrelativistic sector is naturally organized by the Bargmann
central extension of the Galilei group.  Its additional central matter
symmetry is denoted by \(U(1)_M\), and its conserved charge is the total
inertial mass.  We therefore introduce a material mass form
\[
        \mathfrak m_B
\]
on the material manifold \(B\).  In a fixed material designation, the
retained mechanical action is
\begin{equation}
        S_{\rm mat}[\eta;\mathfrak m_B]
        =
        \frac12
        \int_I dt
        \int_B
        |\dot\eta(a,t)|^2\,\mathfrak m_B .
        \label{eq:bare_material_action}
\end{equation}

We now require this mechanical description to respect the localized
Aristotelian material-identity symmetry established in the preceding
subsection.  A time-dependent material redesignation acts as
\begin{equation}
        \widetilde\eta_t
        =
        \eta_t\circ\chi_t,
        \qquad
        \chi_t\in\operatorname{Diff}(B).
        \label{eq:material_redesignation}
\end{equation}
We assume throughout that admissible redesignations preserve the chosen
orientation of \(B\).  Two ingredients of
Eq.~\eqref{eq:bare_material_action} must then be re-expressed: the material
mass form and the material velocity.

Because \(\chi_t\) changes only the designation of the same persistent
matter, a region \(U\subset B\) in the new designation represents the same
matter as \(\chi_t(U)\) in the original designation.  Hence
\[
        \int_U\widetilde{\mathfrak m}_B
        =
        \int_{\chi_t(U)}\mathfrak m_B .
\]
By the change-of-variables theorem,
\[
        \int_{\chi_t(U)}\mathfrak m_B
        =
        \int_U\chi_t^*\mathfrak m_B .
\]
Since this holds for every material region \(U\subset B\),
\begin{equation}
        \boxed{
        \widetilde{\mathfrak m}_B
        =
        \chi_t^*\mathfrak m_B .
        }
        \label{eq:mass_form_transform}
\end{equation}
Equation~\eqref{eq:mass_form_transform} expresses the identity of the same
material mass under redesignation; it is not a dynamical mass-conservation
law.

The ordinary material velocity transforms by the chain rule:
\begin{equation}
\begin{aligned}
        \dot{\widetilde\eta}_t
        &=
        \frac{d}{dt}\bigl(\eta_t\circ\chi_t\bigr)
        \\
        &=
        \dot\eta_t\circ\chi_t
        +
        (T\eta_t\circ\chi_t)\dot\chi_t ,
\end{aligned}
        \label{eq:ordinary_velocity_transform}
\end{equation}
where \(T\eta_t\) denotes the tangent map of \(\eta_t\).
Substituting
Eqs.~\eqref{eq:mass_form_transform} and
\eqref{eq:ordinary_velocity_transform} into
Eq.~\eqref{eq:bare_material_action} gives
\begin{equation}
\begin{aligned}
        S_{\rm mat}
        [\widetilde\eta;\widetilde{\mathfrak m}_B]
        &=
        \frac12
        \int_I dt
        \int_B
        \left|
        \dot\eta_t\circ\chi_t
        +
        (T\eta_t\circ\chi_t)\dot\chi_t
        \right|^2
        \chi_t^*\mathfrak m_B .
\end{aligned}
        \label{eq:bare_action_after_redesignation}
\end{equation}
The additional term
\[
        (T\eta_t\circ\chi_t)\dot\chi_t
\]
is generated solely by the time dependence of the material designation.
Thus the action written directly in terms of \(\dot\eta\) is not invariant
under localized material redesignations.

The preceding subsection has already established the kinematic structure
required to remove this designation dependence.  Localization of the
Aristotelian material-identity symmetry introduces the material connection
\[
        \alpha_t\in\mathfrak X(B)
\]
and the covariant material velocity
\begin{equation}
        D_t^\alpha\eta
        =
        \dot\eta-T\eta\,\alpha_t ,
        \label{eq:covariant_material_velocity}
\end{equation}
which obeys
\begin{equation}
        D_t^{\widetilde\alpha}\widetilde\eta
        =
        \bigl(D_t^\alpha\eta\bigr)\circ\chi_t
        \label{eq:covariant_velocity_transform}
\end{equation}
when the connection transforms according to
\begin{equation}
        T\chi_t\,\widetilde\alpha_t
        =
        \dot\chi_t+\alpha_t\circ\chi_t .
        \label{eq:connection_transform}
\end{equation}
These relations are recalled here only because they are the kinematic
input required by the mechanical action.

Replacing the ordinary material velocity by its covariant counterpart,
the retained mechanical action becomes
\begin{equation}
        \boxed{
        S_{\rm mat}[\eta,\alpha;\mathfrak m_B]
        =
        \frac12
        \int_I dt
        \int_B
        |D_t^\alpha\eta|^2\,\mathfrak m_B .
        }
        \label{eq:covariant_material_action}
\end{equation}

\medskip

\noindent\textbf{Theorem.}
Under the localized material redesignation
\[
        \widetilde\eta_t=\eta_t\circ\chi_t,
        \qquad
        \chi_t\in\operatorname{Diff}(B),
\]
with
\[
        \widetilde{\mathfrak m}_B
        =
        \chi_t^*\mathfrak m_B
\]
and the material connection transforming according to
Eq.~\eqref{eq:connection_transform}, the action
\eqref{eq:covariant_material_action} is invariant:
\[
        S_{\rm mat}
        [\widetilde\eta,\widetilde\alpha;
        \widetilde{\mathfrak m}_B]
        =
        S_{\rm mat}
        [\eta,\alpha;\mathfrak m_B].
\]

\medskip

\noindent\textbf{Proof.}
The transformation laws established above are
\[
        D_t^{\widetilde\alpha}\widetilde\eta
        =
        \bigl(D_t^\alpha\eta\bigr)\circ\chi_t
\]
and
\[
        \widetilde{\mathfrak m}_B
        =
        \chi_t^*\mathfrak m_B .
\]
Substitution into the transformed action gives
\begin{equation}
\begin{aligned}
        S_{\rm mat}
        [\widetilde\eta,\widetilde\alpha;
        \widetilde{\mathfrak m}_B]
        &=
        \frac12
        \int_I dt
        \int_B
        \left|
        (D_t^\alpha\eta)\circ\chi_t
        \right|^2
        \chi_t^*\mathfrak m_B .
\end{aligned}
        \label{eq:transformed_covariant_action}
\end{equation}

For each fixed \(t\), define the scalar function
\[
        f_t
        =
        |D_t^\alpha\eta|^2 .
\]
The pullback of a scalar function is composition:
\[
        \chi_t^*f_t
        =
        f_t\circ\chi_t
        =
        \left|
        (D_t^\alpha\eta)\circ\chi_t
        \right|^2 .
\]
Moreover, pullback respects multiplication of a scalar function by a
differential form:
\[
        \chi_t^*(f_t\,\mathfrak m_B)
        =
        (\chi_t^*f_t)
        (\chi_t^*\mathfrak m_B).
\]
Consequently,
\begin{equation}
        \left|
        (D_t^\alpha\eta)\circ\chi_t
        \right|^2
        \chi_t^*\mathfrak m_B
        =
        \chi_t^*
        \left(
        |D_t^\alpha\eta|^2\mathfrak m_B
        \right).
        \label{eq:pullback_integrand_identity}
\end{equation}
Using Eq.~\eqref{eq:pullback_integrand_identity} in
Eq.~\eqref{eq:transformed_covariant_action},
\[
\begin{aligned}
        S_{\rm mat}
        [\widetilde\eta,\widetilde\alpha;
        \widetilde{\mathfrak m}_B]
        &=
        \frac12
        \int_I dt
        \int_B
        \chi_t^*
        \left(
        |D_t^\alpha\eta|^2\mathfrak m_B
        \right).
\end{aligned}
\]

For each fixed \(t\), the change-of-variables theorem for a top-degree form
\(\omega\) gives
\[
        \int_B\chi_t^*\omega
        =
        \int_{\chi_t(B)}\omega .
\]
Taking
\[
        \omega
        =
        |D_t^\alpha\eta|^2\mathfrak m_B ,
\]
we obtain
\[
\begin{aligned}
        S_{\rm mat}
        [\widetilde\eta,\widetilde\alpha;
        \widetilde{\mathfrak m}_B]
        &=
        \frac12
        \int_I dt
        \int_{\chi_t(B)}
        |D_t^\alpha\eta|^2\mathfrak m_B .
\end{aligned}
\]
Since \(\chi_t:B\to B\) is a diffeomorphism,
\[
        \chi_t(B)=B ,
\]
and therefore
\[
\begin{aligned}
        S_{\rm mat}
        [\widetilde\eta,\widetilde\alpha;
        \widetilde{\mathfrak m}_B]
        &=
        \frac12
        \int_I dt
        \int_B
        |D_t^\alpha\eta|^2\mathfrak m_B
        \\
        &=
        S_{\rm mat}
        [\eta,\alpha;\mathfrak m_B].
\end{aligned}
\]
Hence
\[
        \boxed{
        S_{\rm mat}
        [\widetilde\eta,\widetilde\alpha;
        \widetilde{\mathfrak m}_B]
        =
        S_{\rm mat}
        [\eta,\alpha;\mathfrak m_B].
        }
\]
\hfill\(\square\)

Thus the retained material, or convective, inertial sector is compatible
with the localized Aristotelian material-identity symmetry.  The result
does not yet define a general compressible field theory: density-gradient
inertia and material interaction energies remain absent.  Nor has any
material volume structure, isochoric restriction, or pressure field been
introduced.  These additional structures enter in the subsequent
construction of the incompressible sector.

\subsection{Material volume, physical volume, and incompressibility}
\label{app:material_physical_volume}

The purpose of this subsection is to identify precisely how
incompressibility enters the material description.  The material manifold
\(B\) introduced above is a continuum of persistent material identities;
it does not, by itself, represent physical space or carry a physical
notion of volume.  Physical volume is measured in \(M\).  We must
therefore first relate a collection of material identities in \(B\) to
the region occupied by those same identities in \(M\), and only then can
we formulate what it means for their volume to be preserved.  This
construction leads to the reference volume on \(B\), the corresponding
volume-preserving material redesignations, the Jacobian \(J\), and
finally the incompressibility condition \(J=1\).  Homogeneity will be
introduced only afterwards as an additional physical specialization.

As throughout the material description, the maps
\(\eta_t:B\rightarrow M_t\subset M\) are assumed to be regular
diffeomorphisms onto their images.  The orientations of \(B\) and \(M\)
are chosen so that the reference map \(\eta_{t_0}\), and hence the
continuous material motion, is orientation preserving.

Consider a material region
\[
        A\subset B .
\]
The points of \(A\) specify a particular collection of persistent
material identities.  Since the material mass form
\(\mathfrak m_B\) has already been introduced, the mass assigned to this
material portion is
\begin{equation}
        m(A)
        =
        \int_A \mathfrak m_B .
        \label{eq:app_material_mass_region}
\end{equation}
No notion of volume on \(B\) is required for this statement:
\(\mathfrak m_B\) simply assigns mass to the material identities
contained in \(A\).

Volume enters when these same material identities are realized in
physical space.  Choose a reference time \(t_0\).  The material motion
\[
        \eta_{t_0}:B\longrightarrow M
\]
maps \(A\) onto the physical region
\[
        A_{t_0}
        =
        \eta_{t_0}(A)
        \subset M
\]
occupied by that material at the reference time.  If \(dV_M\) denotes
the physical-space volume form, the physical volume of this material
portion in the reference configuration is
\[
        \int_{\eta_{t_0}(A)}dV_M .
\]

To retain this reference information in the material description, we
define
\begin{equation}
        \mu_B
        =
        \eta_{t_0}^{*}(dV_M).
        \label{eq:app_reference_material_volume}
\end{equation}
It follows that
\begin{equation}
        \int_A\mu_B
        =
        \int_{\eta_{t_0}(A)}dV_M .
        \label{eq:app_reference_volume_region}
\end{equation}
Thus \(\mu_B\) is not an intrinsic physical volume possessed by the
manifold of labels.  It records on \(B\) the physical volume occupied,
in the chosen reference configuration, by each material portion.

Once this reference volume has been assigned, we may ask which material
redesignations leave it unchanged.  A redesignation
\[
        \chi\in\operatorname{Diff}(B)
\]
preserves the reference-volume assignment when
\[
        \chi^*\mu_B=\mu_B .
\]
The corresponding material redesignations therefore form
\begin{equation}
        \operatorname{SDiff}(B,\mu_B)
        =
        \left\{
        \chi\in\operatorname{Diff}(B)
        \; ;\;
        \chi^*\mu_B=\mu_B
        \right\}.
        \label{eq:app_measure_stabilizer}
\end{equation}
If the localized material redesignations are restricted to this
subgroup, their infinitesimal generator \(\alpha_t\) satisfies
\begin{equation}
        \mathcal L_{\alpha_t}\mu_B=0 .
        \label{eq:app_sdiff_connection}
\end{equation}
These statements concern the material description on \(B\): they say
which redesignations preserve the reference volume assigned to the
material identities.

We now return to the evolving physical fluid.  At an arbitrary time
\(t\), the same material identities contained in \(A\) occupy the
physical region
\begin{equation}
        A_t
        =
        \eta_t(A)
        \subset M .
        \label{eq:app_material_region_image}
\end{equation}
The regions \(A\) and \(A_t\) belong to different spaces, but they
describe the same portion of material.  The former identifies which
material elements are being followed; the latter identifies where those
elements are located in physical space.

The physical volume occupied by this material portion at time \(t\) is
\begin{equation}
        V_M(A_t)
        =
        \int_{\eta_t(A)}dV_M .
        \label{eq:app_physical_volume_region}
\end{equation}
To compare this current physical volume with the reference volume of the
same material portion, the two must be represented over corresponding
regions.  The motion \(\eta_t\) supplies precisely this correspondence:
\begin{equation}
        \int_{\eta_t(A)}dV_M
        =
        \int_A\eta_t^*(dV_M).
        \label{eq:app_volume_pullback_integral}
\end{equation}
Thus \(\eta_t^*(dV_M)\) represents on \(A\subset B\) the physical
volume occupied at time \(t\) by the corresponding region
\(\eta_t(A)\subset M\).  It can therefore be compared directly with
\(\mu_B\), which represents the physical volume occupied by the same
material portion in the reference configuration.

We define their local ratio \(J\) by
\begin{equation}
        \eta_t^*(dV_M)
        =
        J\,\mu_B .
        \label{eq:app_jacobian_definition}
\end{equation}
Consequently,
\begin{equation}
        \int_{\eta_t(A)}dV_M
        =
        \int_A J\,\mu_B .
        \label{eq:app_current_volume_material_coordinates}
\end{equation}
The meaning of \(J\) is therefore direct: it measures locally how the
physical volume occupied by a material element at time \(t\) differs
from the physical volume occupied by the same element in the reference
configuration.

In material coordinates \(a^A\) and spatial coordinates \(x^i\), chosen
so that
\[
        \mu_B=d^3a,
        \qquad
        dV_M=d^3x,
\]
the definition above gives the familiar expression
\begin{equation}
        J
        =
        \det\!\left(
        \frac{\partial\eta_t^i}{\partial a^A}
        \right).
        \label{eq:app_jacobian_coordinates}
\end{equation}

The mass attached to the same material identities can now be related to
the physical density.  Since the reference volume \(\mu_B\) has been
defined, the material mass form may be written generally as
\begin{equation}
        \mathfrak m_B
        =
        \rho_0(a)\,\mu_B ,
        \label{eq:app_reference_mass_density}
\end{equation}
where \(\rho_0(a)\) is the physical mass density of the reference
configuration expressed as a function of the material label.  There is
no reason in general for \(\rho_0(a)\) to be uniform.

Let \(\rho(x,t)\) denote the physical mass density at time \(t\).  Since
\(A\) and \(A_t=\eta_t(A)\) describe the same material identities, the
mass assigned to them has the two equivalent representations
\begin{equation}
        \int_A\mathfrak m_B
        =
        \int_{\eta_t(A)}
        \rho(x,t)\,dV_M .
        \label{eq:app_mass_two_descriptions}
\end{equation}
Using
\[
        \mathfrak m_B=\rho_0(a)\mu_B
\]
and
\[
        \eta_t^*(dV_M)=J\,\mu_B,
\]
and expressing the physical-space integral over the corresponding
material region \(A\), Eq.~\eqref{eq:app_mass_two_descriptions} gives
\begin{equation}
        \rho(\eta_t(a),t)\,J(a,t)
        =
        \rho_0(a).
        \label{eq:app_mass_jacobian_relation}
\end{equation}
This relation simply expresses the same material mass in the reference
and current physical descriptions.

We can now state incompressibility in its physical form.  The motion is
incompressible when every material portion occupies the same physical
volume at time \(t\) as it occupied in the reference configuration:
\begin{equation}
        \int_{\eta_t(A)}dV_M
        =
        \int_{\eta_{t_0}(A)}dV_M
        \qquad
        \text{for every }A\subset B .
        \label{eq:app_volume_region_incompressibility}
\end{equation}
Since this equality holds for every material region \(A\), it is
equivalent locally to
\begin{equation}
        J=1 .
        \label{eq:app_isochoric_configuration}
\end{equation}
Equivalently, the physical volume form carried back by the motion remains
equal to its reference value,
\begin{equation}
        \eta_t^*(dV_M)
        =
        \mu_B .
        \label{eq:app_volume_preservation}
\end{equation}

Substitution of \(J=1\) into
Eq.~\eqref{eq:app_mass_jacobian_relation} gives
\begin{equation}
        \rho(\eta_t(a),t)
        =
        \rho_0(a).
        \label{eq:app_density_lagrangian_preservation}
\end{equation}
Thus incompressibility does not require all material elements to have
the same density.  It requires the density carried by each material
element to retain its own reference value along its trajectory.  An
inhomogeneous reference density \(\rho_0(a)\) is therefore entirely
compatible with incompressible motion.

The fluid considered in the present work is obtained by one further
physical specialization: we restrict attention to a homogeneous
incompressible fluid,
\begin{equation}
        \rho_0(a)
        =
        \rho_0
        =
        \mathrm{const.}
        \label{eq:app_homogeneous_density}
\end{equation}
Equation~\eqref{eq:app_density_lagrangian_preservation} then gives
\[
        \rho(x,t)=\rho_0 .
\]
Homogeneity and incompressibility are therefore distinct assumptions:
\(J=1\) expresses preservation of physical volume along the material
motion, whereas \(\rho_0(a)=\mathrm{const.}\) is the additional
specialization to the homogeneous incompressible Euler fluid studied
here.

\subsection{Admissible variations of the incompressible motion}
\label{app:incompressible_variations}

The preceding subsection established incompressibility as preservation of the
physical volume occupied by every material portion.  We now ask which
infinitesimal changes of a material configuration preserve that constraint.
This identifies the admissible directions of variation and their orthogonal
complement with respect to the kinetic \(L^2\) inner product.  The latter
identifies the direction in which the dynamics must act to prevent departure
from the incompressible sector.

The incompressible configurations satisfy
\begin{equation}
\eta^*(dV_M)=\mu_B .
\label{eq:app_isochoric_constraint_D}
\end{equation}
Accordingly, define the space of incompressible configurations by
\begin{equation}
{\cal Q}_\mu
=
\left\{
\eta:B\longrightarrow M
\; ;\;
\eta^*dV_M=\mu_B
\right\}.
\label{eq:app_isochoric_manifold}
\end{equation}

At a fixed physical time, let \(\eta\in{\cal Q}_\mu\) denote the material
configuration under consideration.  We now consider all smooth variations of
this configuration through neighbouring configurations.  A convenient way to
represent an arbitrary variation is to introduce a one-parameter family
\(\eta_s\), with \(\eta_0=\eta\).  The parameter \(s\) has no physical
meaning; it is only a bookkeeping parameter that labels the chosen curve
through configuration space.  Its derivative at \(s=0\),
\begin{equation}
U
=
\left.\frac{d\eta_s}{ds}\right|_{s=0},
\label{eq:app_material_variation}
\end{equation}
is the corresponding variation vector at \(\eta\).  Different choices of the
family \(\eta_s\) generate the different possible variation directions, while
a reparametrization of \(s\) merely rescales the same tangent direction.  In
local coordinates, \(\eta_s=\eta+sU+O(s^2)\), so \(sU\) is the associated
first-order virtual displacement.  The purpose of introducing \(s\) is
therefore only to give a precise representation of an otherwise arbitrary
variation of \(\eta\).

Just as a material velocity is represented spatially by composing with the
inverse configuration map, the variation vector has the spatial
representation
\begin{equation}
w=U\circ\eta^{-1}.
\label{eq:app_spatial_variation}
\end{equation}
Up to this point, the family \(\eta_s\) may be any smooth variation through
the configuration \(\eta\), and it may therefore leave the incompressible
configuration space.  To identify the variation vectors that are tangent to
\({\cal Q}_\mu\), we now restrict attention to those families that remain
inside \({\cal Q}_\mu\) for sufficiently small \(s\).  For such admissible
families,
\begin{equation}
\eta_s^*dV_M=\mu_B
\end{equation}
throughout the variation.  Differentiating this condition at \(s=0\), the
standard variation formula for the pullback of a differential form gives
\cite{arnold_khesin,geomechanics}
\begin{equation}
0
=
\left.\frac{d}{ds}\eta_s^*dV_M\right|_{s=0}
=
\eta^*\!\left(\mathcal L_w dV_M\right).
\label{eq:app_linearized_volume_constraint}
\end{equation}
For a volume form the corresponding standard identity is
\cite{arnold_khesin,geomechanics}
\begin{equation}
\mathcal L_w dV_M
=
(\nabla\!\cdot w)\,dV_M .
\end{equation}
Here \(\nabla\!\cdot w\) is the local fractional rate of change of physical
volume generated by the spatial variation field \(w\).  Combining the two
preceding identities gives
\begin{equation}
0
=
\eta^*\!\left[
(\nabla\!\cdot w)\,dV_M
\right].
\end{equation}
Because \(\eta\) is a diffeomorphism, its pullback \(\eta^*\) is invertible:
the pullback of a differential form can vanish only if the original form
vanishes.  Hence
\begin{equation}
(\nabla\!\cdot w)\,dV_M=0,
\end{equation}
and therefore the linearized incompressibility condition is
\begin{equation}
\nabla\!\cdot w=0.
\label{eq:app_div_free_variation}
\end{equation}
Thus
\begin{equation}
T_\eta{\cal Q}_\mu
=
\left\{
U:
\nabla\!\cdot(U\circ\eta^{-1})=0
\right\}.
\label{eq:app_isochoric_tangent_space}
\end{equation}

We now specialize to the homogeneous sector,
\begin{equation}
\rho_0=\mathrm{const.},
\end{equation}
for which the kinetic energy defines the \(L^2\) inner product
\begin{equation}
\langle U_1,U_2\rangle_\eta
=
\rho_0\int_M
w_1\cdot w_2\,dV_M,
\qquad
w_i=U_i\circ\eta^{-1}.
\label{eq:app_kinetic_inner_product}
\end{equation}
For the periodic domains considered in the present work, the
Helmholtz--Hodge decomposition gives
\begin{equation}
w=w_{\parallel}+\nabla\phi,
\qquad
\nabla\!\cdot w_{\parallel}=0.
\label{eq:app_helmholtz_split}
\end{equation}
The two parts are orthogonal in the kinetic inner product because
\begin{equation}
\int_M
w_{\parallel}\cdot\nabla\phi\,dV_M
=
-\int_M
\phi\,\nabla\!\cdot w_{\parallel}\,dV_M
=
0.
\label{eq:app_helmholtz_orthogonality}
\end{equation}
The same conclusion holds under the usual impermeable boundary conditions.

Returning to material variables,
\begin{equation}
U=U_{\parallel}+U_{\perp},
\qquad
U_{\parallel}=w_{\parallel}\circ\eta,
\qquad
U_{\perp}=(\nabla\phi)\circ\eta.
\end{equation}
Hence, with respect to the kinetic \(L^2\) inner product,
\begin{equation}
T_\eta\operatorname{Diff}(B,M)
=
T_\eta{\cal Q}_\mu
\oplus
N_\eta{\cal Q}_\mu,
\label{eq:app_tangent_normal_split}
\end{equation}
where the tangent directions are represented spatially by divergence-free
vector fields and the orthogonal directions by gradients.

The physical meaning of this decomposition is immediate.  A divergence-free
virtual displacement remains within the incompressible set, whereas a
gradient displacement points away from it by attempting to change local
physical volume.  The decomposition therefore identifies geometrically the
directions along which a motion would begin to leave the incompressible
sector.

This is the same \(L^2\) structure that appears in Arnold's formulation of
incompressible Euler flow, where the dynamics is posed directly on the group
of volume-preserving diffeomorphisms and the kinetic energy supplies the
\(L^2\) metric \cite{arnold,arnold_khesin}.  Here we instead retain the larger
material configuration space long enough to display explicitly the directions
excluded by incompressibility.  The decomposition therefore supplies the
tangent and normal structure required for the incompressible construction
developed next.  The following subsection embeds this geometry in the singular
incompressible limit, introduces the corresponding material internal field,
and subsequently uses the kinematics of the material congruence to determine
that field.

\subsection{Stabilizer reduction and the material internal field}
\label{app:material_congruence_isochoric}

The preceding construction has already supplied the gauge-covariant inertial
mechanics.  In the homogeneous sector considered here,
\(\rho_0=\mathrm{const}\), and the covariant material velocity
\[
        V=D_t^\alpha\eta
\]
enters the kinetic action
\begin{equation}
        S_{\rm mat}[\eta,\alpha]
        =
        \frac12
        \int_I dt\int_B
        \rho_0 |V|^2\,\mu_B .
        \label{eq:app_secunda_inertial_action}
\end{equation}
This action contains only the ordinary inertia associated with changes of the
velocity field.  It is therefore not the most general purely inertial field
theory: in particular, the Weizs\"acker, or density-gradient, contribution to
field inertia is omitted.  Retaining that additional inertial sector leads, in
the non-relativistic case, to the Schr\"odinger-fluid description.  Here we
deliberately retain only the ordinary velocity-inertia sector.
Here and below, $\mathfrak D_t^\alpha=\partial_t-
\alpha^A\partial_A$ denotes the gauge-covariant material
time derivative, acting componentwise on spatial Cartesian
components. Its unconstrained equation is
\begin{equation}
        A
        =
        \mathfrak D_t^\alpha V
        =0 .
        \label{eq:app_secunda_free_inertial_motion}
\end{equation}
This is the pressureless continuum, commonly referred to as pressureless Euler
flow or dust.  An ordinary compressible mechanical completion of
Eq.~\eqref{eq:app_secunda_inertial_action} supplements this velocity inertia
by a volumetric potential-energy sector.  Anticipating the volume variable
introduced below, one may write such a theory schematically as
\begin{equation}
        S_\kappa[\eta,\alpha]
        =
        S_{\rm mat}[\eta,\alpha]
        -
        \int_I dt\int_B U_\kappa(J)\,\mu_B ,
        \label{eq:app_secunda_compressible_action}
\end{equation}
where the finite bulk modulus \(\kappa\) controls the energetic cost of
volume change.  The field conjugate to that change is then determined
constitutively,
\begin{equation}
        \Pi_\kappa
        =
        -\frac{\partial U_\kappa}{\partial J}.
        \label{eq:app_secunda_compressible_conjugate}
\end{equation}
Thus, at finite stiffness, \(J\) is a genuine dynamical degree of freedom and
its conjugate internal field is supplied directly by the potential energy.

The present paper is concerned with the incompressible sector.  That sector is
not obtained by a regular substitution into the compressible constitutive law;
it is a singular stiff-potential-to-constraint limit.  For example,
\begin{equation}
        U_\kappa(J)
        =
        \frac{\kappa}{2}(J-J_0)^2
        \label{eq:app_secunda_stiff_potential}
\end{equation}
gives
\begin{equation}
        \Pi_\kappa
        =
        -\kappa(J-J_0).
        \label{eq:app_secunda_stiff_conjugate}
\end{equation}
As \(\kappa\to\infty\), finite-energy motions are driven to
\(J\to J_0\), while \(\Pi_\kappa\) may approach a finite nonzero field.
The volumetric degree of freedom is therefore frozen onto a constraint
manifold, but its conjugate internal field survives.

For this class of singular limits the constrained theory may be constructed
directly.  One identifies the limiting constraint manifold and its admissible
tangent variations, introduces the surviving dual field, derives the
corresponding constrained momentum equation, and finally imposes preservation
of the constraint under the motion in order to determine that field.  The
construction below is the realization of this stiff-potential-to-constraint
procedure for the isochoric material sector.

\paragraph{General stabilizer reduction.}
Let a symmetry group \(G\) act on a class \(\mathcal Q\) of structures carried
by the material space.  Typical examples are volume forms or metrics.  Choose
a reference structure \(q_0\in\mathcal Q\).  The subgroup that leaves it
unchanged is
\begin{equation}
        H
        =
        \operatorname{Stab}_G(q_0)
        =
        \{g\in G: g\!\cdot\! q_0=q_0\}.
        \label{eq:app_general_stabilizer}
\end{equation}
For example, if \(G=\operatorname{Diff}(B)\) and \(q_0\) is a material volume
form, then \(H\) is the subgroup of volume-preserving diffeomorphisms.  If
\(q_0\) is a metric, \(H\) is the subgroup that preserves that metric.

Let \(q[\eta]\) denote the structure generated by a material configuration
\(\eta\).  We introduce a field
\begin{equation}
        \Phi[q[\eta];q_0]
\end{equation}
that measures departure from the chosen reference structure and is defined so
that
\begin{equation}
        \Phi[q[\eta];q_0]=0
        \qquad\Longleftrightarrow\qquad
        q[\eta]=q_0 .
        \label{eq:app_abstract_reduced_sector}
\end{equation}
We do not specify \(\Phi\) further at this stage, because its concrete form
depends on the particular structure being preserved.

A variation of the material configuration produces a corresponding change
\(\delta\Phi\).  We denote by \(\Pi\) the field dual to these changes, with the
natural scalar pairing
\begin{equation}
        \boxed{
        \langle\Pi,\delta\Phi\rangle .
        }
        \label{eq:app_abstract_pairing}
\end{equation}
In a finite-dimensional analogy, if the departure variables are
\(\Phi^a\), then the pairing is simply \(\Pi_a\,\delta\Phi^a\).  For fields on
\(B\), the corresponding pairing is realized by integration.  In a scalar
representation one may write schematically
\begin{equation}
        \langle\Pi,\delta\Phi\rangle
        =
        \int_B \Pi\,\delta\Phi\,d\nu_B,
        \label{eq:app_abstract_field_pairing}
\end{equation}
where \(d\nu_B\) is the material integration measure.  Its role here is only
to define the field pairing; it need not be the structure whose preservation
selects \(H\).

The purely inertial action describes the broader class of material motions
associated with \(G\).  Choosing the stabilizer \(H\subset G\) selects a
particular class of admissible motions, so the variational principle must be
supplemented accordingly.  The fields \(\Phi\), \(\delta\Phi\), and \(\Pi\)
already provide the natural scalar contribution, linear in the virtual change,
\begin{equation}
        \boxed{
        \delta W_H
        =
        \langle\Pi,\delta\Phi\rangle .
        }
        \label{eq:app_abstract_virtual_work}
\end{equation}
The dynamics in the \(H\)-sector may therefore be written in the virtual-work
form
\begin{equation}
        \boxed{
        \delta S_{\rm mat}
        +
        \int_I \langle\Pi,\delta\Phi\rangle\,dt
        =0,
        \qquad
        \Phi=0 .
        }
        \label{eq:app_abstract_dalembert}
\end{equation}
For a regular constraint this is mathematically equivalent to the standard
Lagrange-multiplier formulation: the same equations follow from the augmented
action
\[
        S_{\rm aug}
        =
        S_{\rm mat}
        +
        \int_I \langle\Pi,\Phi\rangle\,dt,
\]
with variation with respect to both \(\eta\) and \(\Pi\).  Thus \(\Pi\) has the
standard variational role of the multiplier enforcing \(\Phi=0\), while the
present construction keeps explicit its geometrical origin as the field dual
to departures from the preserved structure.  This is the constrained
material variational framework used in continuum mechanics by Marsden,
Pekarsky, Shkoller and West~\cite{marsden_pekarsky_shkoller_west}.

\paragraph{Specialization to the material volume stabilizer.}
For incompressible material motion,
\begin{equation}
        G=\operatorname{Diff}(B),
        \qquad
        q_0=\mu_B,
        \qquad
        H=\operatorname{SDiff}(B,\mu_B)
        =\operatorname{Stab}_{\operatorname{Diff}(B)}(\mu_B).
        \label{eq:app_diff_sdiff_pair}
\end{equation}
The structure generated by the configuration is the pulled-back spatial volume
form.  Define the Jacobian \(J\) by
\begin{equation}
        \eta^*dV_M=J\,\mu_B .
        \label{eq:app_J_definition}
\end{equation}
Let \(J_0\) denote the reference value that characterizes the preserved volume
structure and define the Jacobian deviation
\begin{equation}
        \boxed{
        \Delta J:=J-J_0 .
        }
        \label{eq:app_fluid_reduction_field}
\end{equation}
The reduced sector is
\begin{equation}
        \Delta J=0 .
        \label{eq:app_fluid_stabilizer_condition}
\end{equation}
For volume preservation,
\begin{equation}
        J_0=1,
        \label{eq:app_reference_jacobian}
\end{equation}
so that \(\Delta J=J-1\).  Thus the abstract departure field \(\Phi\) is
realized here by the deviation of the Jacobian from its reference value.

Because \(\Delta J\) is a scalar field, its dual field \(\Pi(a,t)\) is also
a scalar in the present representation.  For the present incompressible theory
we choose the material integration measure in
Eq.~\eqref{eq:app_abstract_field_pairing} to be the fixed reference volume
form \(\mu_B\).  Its use as an integration measure is logically distinct from
its separate role in defining \(\operatorname{SDiff}(B,\mu_B)\).  The pairing
therefore becomes
\begin{equation}
        \boxed{
        \delta W_H
        =
        \int_B
        \Pi\,\delta(\Delta J)\,\mu_B .
        }
        \label{eq:app_fluid_duality_pairing}
\end{equation}
Since \(J_0\) is fixed,
\begin{equation}
        \delta(\Delta J)=\delta J .
\end{equation}
For a configuration variation \(\delta\eta\),
\begin{equation}
        \delta J
        =
        J K^A{}_i\,\partial_A\delta\eta^i .
        \label{eq:app_delta_J}
\end{equation}
Hence
\begin{equation}
\begin{aligned}
        \delta W_H
        &=
        \int_B
        \Pi J K^A{}_i\,
        \partial_A\delta\eta^i\,\mu_B
        \\
        &=
        -
        \int_B
        J K^A{}_i(\partial_A\Pi)\,
        \delta\eta^i\,\mu_B ,
\end{aligned}
        \label{eq:app_isochoric_force_variation}
\end{equation}
where the boundary term vanishes under the assumed admissible boundary conditions and the Piola identity
\begin{equation}
        \partial_A(JK^A{}_i)=0
        \label{eq:app_piola_identity}
\end{equation}
has been used.  Define the material representation of the spatial gradient by
\begin{equation}
        (\nabla_\eta\Pi)^i
        =
        \delta^{ij}K^A{}_j\partial_A\Pi .
        \label{eq:app_material_gradient_pi}
\end{equation}
The Euclidean metric \(\delta^{ij}\) has been written explicitly here to
raise the spatial index; equivalently,
\((\nabla_\eta\Pi)_i=K^A{}_i\partial_A\Pi\).
The corresponding material internal force density is therefore
\begin{equation}
        -J\nabla_\eta\Pi .
        \label{eq:app_stabilizer_force_density}
\end{equation}

The kinetic action satisfies, after the usual integration by parts in time,
\begin{equation}
        \delta S_{\rm mat}
        =
        -\int_I dt\int_B
        \rho_0 A\cdot\delta\eta\,\mu_B .
\end{equation}
Substitution into the constrained variational statement
\eqref{eq:app_abstract_dalembert} gives the material momentum equation,
together with the volume constraint,
\begin{equation}
        \boxed{
        \rho_0 A
        =
        -J\nabla_\eta\Pi,
        \qquad
        \Delta J=0 .
        }
        \label{eq:app_completed_material_equation}
\end{equation}
On the reduced sector \(J=J_0=1\), this becomes
\begin{equation}
        \boxed{
        A
        =
        -\frac{1}{\rho_0}\nabla_\eta\Pi .
        }
        \label{eq:app_completed_material_acceleration}
\end{equation}
The two additional fields appearing in the material description have different
roles.  The connection \(\alpha\) is kinematic: it enters the covariant
material velocity and implements covariance under localized material
redesignations in \(G=\operatorname{Diff}(B)\).  The field \(\Pi\), by
contrast, is the material internal field conjugate to volume change, and its
pairing with \(\delta(\Delta J)\) supplies the corresponding virtual volume
work.

The field \(\Pi\) appearing in the material momentum equation is therefore the
finite internal field that survives the singular incompressible limit of the
volumetric potential-energy sector.  The constraint \(J=J_0\) no longer
determines this field constitutively, so an additional compatibility condition
is required.  The material-congruence kinematics developed next supplies this
condition; combined with the material momentum equation, it determines
\(\Pi\) and thereby completes the theory of Aristotelian-covariant isochoric
motion at the level of the material-coordinate description.

\paragraph{Material congruence and the field equation for \(\Pi\).}
Equation~\eqref{eq:app_completed_material_acceleration} gives the material
momentum equation and specifies how the internal field \(\Pi\) generates
acceleration.  It does not, by itself, determine \(\Pi\).  The missing equation
comes from the requirement that the motion remain in the isochoric sector
\(J=J_0\).

A material motion
\begin{equation}
        \eta_t:B\longrightarrow M
\end{equation}
may be viewed as a congruence of trajectories
\begin{equation}
        t\longmapsto \eta_t(a),
        \qquad a\in B,
\end{equation}
with neighbouring material labels defining neighbouring trajectories.  Let
\(a^A\), \(A=1,2,3\), denote local coordinates on \(B\), and let \(x^i\),
\(i=1,2,3\), denote components in physical space along the motion.  Thus
\begin{equation}
        \partial_A
        \equiv
        \frac{\partial}{\partial a^A}.
\end{equation}

The velocity \(V\) is spatial-valued but materially parametrized,
\begin{equation}
        V(a,t)\in T_{\eta_t(a)}M .
\end{equation}
Its material gradient is
\begin{equation}
        (\operatorname{Grad}_B V)^i{}_A
        =
        \partial_A V^i .
\end{equation}
The deformation gradient
\begin{equation}
        F^i{}_A
        =
        \partial_A\eta^i
\end{equation}
has inverse \(K=F^{-1}\), with components \(K^A{}_i\), so that
\begin{equation}
        K^A{}_iF^i{}_B=\delta^A{}_B,
        \qquad
        F^i{}_AK^A{}_j=\delta^i{}_j.
\end{equation}

The velocity-gradient tensor along the material motion is
\begin{equation}
        L^i{}_j
        =
        (\operatorname{Grad}_B V)^i{}_A K^A{}_j
        =
        \partial_A V^i\,K^A{}_j .
        \label{eq:app_congruence_velocity_gradient}
\end{equation}
Its trace,
\begin{equation}
        \Theta
        =
        \operatorname{tr}L
        =
        K^A{}_i\partial_A V^i,
        \label{eq:app_congruence_dilatation}
\end{equation}
is the local dilatation of the material congruence.

The connection between this quantity and the isochoric constraint follows
from the evolution of the pulled-back spatial volume.  Since the localized
material redesignations in the present sector preserve the reference volume
form,
\begin{equation}
        \mathcal L_\alpha\mu_B=0,
\end{equation}
and
\begin{equation}
        (\partial_t-\mathcal L_\alpha)(J\mu_B)
        =
        J\Theta\,\mu_B .
        \label{eq:app_covariant_J_theta}
\end{equation}
Equivalently,
\begin{equation}
        (\partial_t-\alpha^A\partial_A)J
        =
        J\Theta .
        \label{eq:app_covariant_J_theta_scalar}
\end{equation}
Hence a motion satisfying
\begin{equation}
        J=J_0=\mathrm{const}
\end{equation}
must satisfy
\begin{equation}
        \Theta=0.
\end{equation}
Thus the isochoric condition implies zero local dilatation; conversely,
zero dilatation preserves \(J=J_0\) once that condition is imposed initially.
Because the constraint must hold throughout the motion, we must now determine
the condition under which \(\Theta=0\) is preserved.

Recall the material acceleration
\[
        A=\mathfrak D_t^\alpha V
\]
introduced in Eq.~\eqref{eq:app_secunda_free_inertial_motion}, and define
\begin{equation}
        Q
        =
        \operatorname{tr}(L^2)
        =
        L^i{}_jL^j{}_i .
        \label{eq:app_congruence_Q}
\end{equation}
The kinematic evolution of the velocity-gradient tensor has the flat-space
Riccati form
\[
        \mathfrak D_t^\alpha L
        =
        \operatorname{Grad}_\eta A-L^2,
        \qquad
        (\operatorname{Grad}_\eta A)^i{}_j
        =
        K^A{}_j\partial_AA^i .
\]
Taking its trace gives the Raychaudhuri relation
\cite{raychaudhuri1955,geomechanics}
\begin{equation}
        \boxed{
        \mathfrak D_t^\alpha\Theta
        =
        \operatorname{Div}_\eta A
        -
        \operatorname{tr}(L^2).
        }
        \label{eq:app_material_raychaudhuri_new}
\end{equation}
Here
\begin{equation}
        \operatorname{Div}_\eta A
        =
        K^A{}_i\partial_A A^i .
\end{equation}
No dynamical equation has entered this identity: it describes kinematically
how the dilatation of neighbouring material trajectories evolves for a given
acceleration field.

Its role is already visible in the unconstrained inertial theory.  There
\(A=0\), so
\begin{equation}
        \mathfrak D_t^\alpha\Theta
        =
        -Q .
        \label{eq:app_inertial_dilatation_production}
\end{equation}
Thus even if an unconstrained inertial motion is instantaneously isochoric,
\(\Theta=0\), it will not in general remain so.  The restriction to the
volume-preserving stabilizer therefore requires an internal acceleration that
preserves the zero-dilatation condition.

For the constrained material theory that acceleration has already been
obtained from the variational principle,
\begin{equation}
        A
        =
        -\frac{1}{\rho_0}\nabla_\eta\Pi .
\end{equation}
Preservation of the isochoric sector requires
\begin{equation}
        \mathfrak D_t^\alpha\Theta=0.
\end{equation}
Substitution of the material momentum equation into the kinematic
Raychaudhuri relation therefore gives
\begin{equation}
        \boxed{
        -
        \operatorname{Div}_\eta
        \left(
        \frac{1}{\rho_0}\nabla_\eta\Pi
        \right)
        =
        Q
        =
        \operatorname{tr}(L^2).
        }
        \label{eq:app_isochoric_compatibility_pi}
\end{equation}
The two ingredients have distinct roles.  The constrained action supplies the
material momentum equation and hence the way in which \(\Pi\) generates
acceleration; the material-congruence kinematics supplies the independent
compatibility condition that this acceleration must satisfy in order to
preserve the isochoric sector.  Their combination determines \(\Pi\).  At this
point the incompressible theory is closed entirely at the level of the
material-coordinate description, before any Eulerian pressure field is
introduced.

Since the formulation used in this paper is periodic, it remains useful to
verify the corresponding solvability condition for the material elliptic
problem.  This is a domain-specific consistency check and is not part of the
general argument above.  Define
\begin{equation}
        \nabla_{\eta i}
        =
        K^A{}_i\partial_A .
        \label{eq:app_material_pulled_derivative}
\end{equation}
Then
\begin{equation}
        \Theta
        =
        \nabla_{\eta i}V^i,
        \qquad
        Q
        =
        (\nabla_{\eta j}V^i)
        (\nabla_{\eta i}V^j).
\end{equation}
On the reduced sector \(J=1\), the Piola identity gives
\(\partial_AK^A{}_i=0\).  For sufficiently smooth periodic material motions,
integration by parts therefore yields
\begin{equation}
\begin{aligned}
        \int_B Q\,\mu_B
        &=
        \int_B
        (\nabla_{\eta j}V^i)
        (\nabla_{\eta i}V^j)\,\mu_B
        \\
        &=
        -
        \int_B
        V^i\,
        \nabla_{\eta j}
        (\nabla_{\eta i}V^j)\,\mu_B
        \\
        &=
        -
        \int_B
        V^i\,
        \nabla_{\eta i}\Theta\,\mu_B
        =0 .
\end{aligned}
        \label{eq:app_material_Q_zero_mean}
\end{equation}
To see the third equality explicitly, let \(f(a,t)\) be any smooth scalar
field and let \(\widehat f(x,t)=f(\eta^{-1}(x,t),t)\) be its spatial
representative.  Then
\begin{equation}
        \nabla_{\eta i}f
        =
        K^A{}_i\partial_A f
        =
        (\partial_i\widehat f)\circ\eta .
\end{equation}
Thus applying \(\nabla_{\eta i}\) and \(\nabla_{\eta j}\) in either order is
just taking the two mixed spatial derivatives of \(\widehat f\), which are
equal for a smooth scalar.  Applied componentwise to \(V^j\), this gives
\[
        \nabla_{\eta j}\nabla_{\eta i}V^j
        =
        \nabla_{\eta i}\nabla_{\eta j}V^j
        =
        \nabla_{\eta i}\Theta .
\]
Equation~\eqref{eq:app_material_Q_zero_mean} shows that the source of the
periodic elliptic problem has zero spatial mean, which is the required
solvability condition because the spatial integral of the divergence on the
left-hand side of Eq.~\eqref{eq:app_isochoric_compatibility_pi} vanishes on a
periodic domain.  The solution is not unique: if \(\Pi(a,t)\) is a solution,
then so is
\[
        \Pi(a,t)+C(t)
\]
for any spatially uniform function \(C(t)\).  Equivalently, the spatial mean
of \(\Pi\), or zero Fourier mode in the corresponding periodic
representation, is not fixed by the elliptic equation.  This freedom has no
dynamical effect because only \(\nabla_\eta\Pi\) enters the material momentum
equation.

This completes the material formulation.  We now pass from material to spatial
coordinates and recover the Eulerian field-theoretic description of the fluid
motion.

\subsection{Eulerian field reduction}
\label{app:eulerian_reduction}

The preceding subsection completed the mechanics entirely in material
variables.  That material formulation is already covariant under the localized
material-redesignation symmetry; Eulerian reduction does not create this
covariance.  We now change representation to physical space.  No additional
dynamical principle is introduced: the Eulerian fields below are the spatially
parametrized representatives of the same material dynamics.

The covariant material velocity
\begin{equation}
        V(a,t)\in T_{\eta_t(a)}M
\end{equation}
is already spatial-valued, but it is still parametrized by the material label
\(a\).  Its Eulerian representative is obtained by composing with the inverse
motion,
\begin{equation}
        \boxed{
        u(x,t)
        =
        (D_t^\alpha\eta)\circ\eta^{-1}(x,t)
        =
        [\dot\eta-T\eta\,\alpha]\circ\eta^{-1}(x,t).
        }
        \label{eq:app_eulerian_velocity_reduction}
\end{equation}
Thus the material connection has not disappeared: it is already contained in
the covariant material velocity whose spatial representative is \(u\).

Under a time-dependent material redesignation,
\begin{equation}
        \widetilde\eta
        =
        \eta\circ\chi_t,
\end{equation}
the connection transforms according to
\begin{equation}
        T\chi_t\,\widetilde\alpha_t
        =
        \dot\chi_t+\alpha_t\circ\chi_t .
\end{equation}
Consequently
\begin{equation}
        D_t^{\widetilde\alpha}\widetilde\eta
        =
        (D_t^\alpha\eta)\circ\chi_t,
\end{equation}
while
\begin{equation}
        \widetilde\eta^{-1}
        =
        \chi_t^{-1}\circ\eta^{-1}.
\end{equation}
It follows that
\begin{equation}
        \widetilde u
        =
        (D_t^{\widetilde\alpha}\widetilde\eta)
        \circ\widetilde\eta^{-1}
        =
        u .
\end{equation}
The Eulerian velocity is therefore invariant under the time-dependent material
redesignations associated with Aristotelian material identity.

The material dilatation becomes
\begin{equation}
        \Theta\circ\eta^{-1}
        =
        \nabla\!\cdot u,
\end{equation}
so that
\begin{equation}
        \Theta=0
        \qquad\Longleftrightarrow\qquad
        \nabla\!\cdot u=0 .
        \label{eq:app_reduced_incompressibility}
\end{equation}

We next reduce the material acceleration.  Write
\begin{equation}
        a(x,t)=\eta_t^{-1}(x),
        \qquad
        a^A(x,t)=(\eta_t^{-1})^A(x),
        \qquad
        x=\eta_t(a(x,t)),
\end{equation}
where \(a^A\), \(A=1,2,3\), are the material-coordinate components of the
inverse map.  Differentiating the last relation at fixed \(x\) gives
\begin{equation}
        0
        =
        \dot\eta^i
        +
        F^i{}_A
        \left.\partial_t a^A\right|_x .
        \label{eq:app_inverse_map_time_1}
\end{equation}
Since
\begin{equation}
        V
        =
        \dot\eta-F\alpha_t,
        \qquad
        \dot\eta
        =
        V+F\alpha_t,
\end{equation}
Eq.~\eqref{eq:app_inverse_map_time_1} becomes
\begin{equation}
        \boxed{
        \left.\partial_t a^A\right|_x
        =
        -K^A{}_iV^i-\alpha^A .
        }
        \label{eq:app_inverse_map_time_2}
\end{equation}
Now
\begin{equation}
        u^i(x,t)
        =
        V^i(a(x,t),t),
\end{equation}
so the chain rule gives
\begin{equation}
        \partial_tu^i
        =
        \left[
        \partial_tV^i
        -
        \partial_AV^i
        \left(K^A{}_jV^j+\alpha^A\right)
        \right]\circ\eta^{-1} .
        \label{eq:app_eulerian_time_derivative}
\end{equation}
On the other hand,
\begin{equation}
        u^j\partial_ju^i
        =
        \left[
        V^jK^A{}_j\partial_AV^i
        \right]\circ\eta^{-1} .
        \label{eq:app_eulerian_convective_term}
\end{equation}
Adding Eqs.~\eqref{eq:app_eulerian_time_derivative} and
\eqref{eq:app_eulerian_convective_term} first gives
\begin{equation}
        \partial_tu^i+u^j\partial_ju^i
        =
        \left[
        \partial_tV^i-\alpha^A\partial_AV^i
        \right]\circ\eta^{-1}.
\end{equation}
Using the definition of the gauge-covariant material acceleration,
\begin{equation}
        (\mathfrak D_t^\alpha V)^i
        =
        \partial_tV^i-\alpha^A\partial_AV^i,
\end{equation}
we therefore obtain
\begin{equation}
        \boxed{
        (\mathfrak D_t^\alpha V)^i\circ\eta^{-1}
        =
        \partial_tu^i
        +
        u^j\partial_ju^i .
        }
        \label{eq:app_material_acceleration_reduction}
\end{equation}

We now give the Eulerian interpretation of the material internal field.  Define
its Eulerian representative by
\begin{equation}
        P(x,t)
        =
        \Pi\circ\eta^{-1}(x,t),
        \label{eq:app_eulerian_internal_field}
\end{equation}
and, in the constant-density sector, define
\begin{equation}
        p
        =
        \frac{P}{\rho_0}
        =
        \frac{1}{\rho_0}\Pi\circ\eta^{-1} .
        \label{eq:app_pressure_identification}
\end{equation}
To reduce the material gradient, use the chain rule at fixed \(t\):
\begin{equation}
\begin{aligned}
        \partial_iP
        &=
        \partial_A\Pi\,
        \frac{\partial a^A}{\partial x^i}
        \\
        &=
        K^A{}_i\partial_A\Pi .
\end{aligned}
\end{equation}
Hence
\begin{equation}
        (\nabla_\eta\Pi)\circ\eta^{-1}
        =
        \nabla P,
\end{equation}
and, because \(\rho_0\) is constant, \(\nabla p=(1/\rho_0)\nabla P\).  The
material equation
\eqref{eq:app_completed_material_acceleration} becomes
\begin{equation}
        \boxed{
        \partial_tu
        +(u\!\cdot\!\nabla)u
        =
        -\nabla p,
        \qquad
        \nabla\!\cdot u=0 .
        }
        \label{eq:app_reduced_euler_equation}
\end{equation}
Thus the Eulerian representative of the material internal field is precisely
the pressure field, up to the constant-density normalization in
Eq.~\eqref{eq:app_pressure_identification}.

The material compatibility equation reduces at the same time.  Since
\begin{equation}
        u^i(x,t)=V^i(a(x,t),t),
\end{equation}
the spatial derivative is
\begin{equation}
        \partial_j u^i
        =
        \left(
        \partial_AV^i\,K^A{}_j
        \right)\circ\eta^{-1}.
\end{equation}
Using Eq.~\eqref{eq:app_congruence_velocity_gradient}, this gives
\begin{equation}
        L^i{}_j\circ\eta^{-1}
        =
        \partial_j u^i .
\end{equation}
Therefore, from \(Q=L^i{}_jL^j{}_i\),
\begin{equation}
        Q\circ\eta^{-1}
        =
        \partial_j u^i\,\partial_i u^j .
\end{equation}

For the divergence term, define
\begin{equation}
        W
        =
        \frac{1}{\rho_0}\nabla_\eta\Pi .
\end{equation}
The preceding gradient reduction gives
\begin{equation}
        W\circ\eta^{-1}
        =
        \frac{1}{\rho_0}\nabla P
        =
        \nabla p .
\end{equation}
Since
\begin{equation}
        \operatorname{Div}_\eta W
        =
        K^A{}_i\partial_AW^i,
\end{equation}
the same chain rule gives
\begin{equation}
\begin{aligned}
        (\operatorname{Div}_\eta W)\circ\eta^{-1}
        &=
        \partial_i(W^i\circ\eta^{-1})
        \\
        &=
        \partial_i\partial_i p
        =
        \Delta p .
\end{aligned}
\end{equation}
Thus Eq.~\eqref{eq:app_isochoric_compatibility_pi} becomes
\begin{equation}
        \boxed{
        -\Delta p
        =
        \partial_j u^i\,\partial_i u^j .
        }
        \label{eq:app_pressure_poisson_eulerian}
\end{equation}

\subsection{Reduction to the vorticity field}
\label{app:vorticity_reduction}

The Eulerian reduction leaves the divergence-free velocity field
\begin{equation}
        u=(D_t^\alpha\eta)\circ\eta^{-1},
\end{equation}
which, as shown above, is invariant under the time-dependent material
redesignations associated with Aristotelian material identity.  We now pass to
the vorticity field.  The pressure-gradient term then drops out of the
evolution equation because the curl of a gradient vanishes.

Let \(u^\flat\) denote the metric-dual one-form of the Eulerian velocity and
define the vorticity two-form
\begin{equation}
        \boxed{
        \Omega
        =
        du^\flat .
        }
        \label{eq:app_reduced_vorticity_two_form}
\end{equation}
The identity
\begin{equation}
        i_u\Omega
        =
        (\nabla_u u)^\flat
        -
        d\!\left(\frac12|u|^2\right)
\end{equation}
puts the Euler equation
\eqref{eq:app_reduced_euler_equation} in one-form form,
\begin{equation}
        \partial_tu^\flat+i_u\Omega
        =
        -d\mathcal B,
        \qquad
        \mathcal B
        =
        p+\frac12|u|^2 .
        \label{eq:app_reduced_lamb_bernoulli}
\end{equation}
Taking the exterior derivative gives
\begin{equation}
        \partial_t\Omega+d\,i_u\Omega=0,
\end{equation}
because \(d^2\mathcal B=0\).  Since \(d\Omega=0\), Cartan's identity
\begin{equation}
        \mathcal L_u\Omega
        =
        d\,i_u\Omega+i_u d\Omega
\end{equation}
therefore yields
\begin{equation}
        \boxed{
        \partial_t\Omega
        +
        \mathcal L_u\Omega
        =
        0 .
        }
        \label{eq:app_reduced_vorticity_transport}
\end{equation}
The pressure remains essential in the velocity equation, but it does not enter
directly into the transport equation for \(\Omega\) because
\(d(dp)=0\), equivalently \(\nabla\times\nabla p=0\).

In three spatial dimensions the two-form may equivalently be represented by
the vorticity vector \(\omega\) \cite{arnold_khesin},
\begin{equation}
        \Omega
        =
        \iota_\omega dV_M,
        \qquad
        \omega=\nabla\times u .
        \label{eq:app_vorticity_vector_identification}
\end{equation}
The corresponding physical kinetic Hamiltonian for homogeneous density is
\cite{arnold,arnold_khesin}
\[
        \mathcal H_{\rm E}[u]
        =
        \frac{\rho_0}{2}
        \int_M |u|^2\,dV_M .
\]
The line-vortex formulation developed in Section~\ref{app:euler_derived_vortex_mechanics} uses
the corresponding Hamiltonian per
unit constant density,
\begin{equation}
        H_{\rm E}[u]
        :=
        \frac{\mathcal H_{\rm E}}{\rho_0}
        =
        \frac12
        \int_M |u|^2\,dV_M .
        \label{eq:app_reduced_euler_hamiltonian}
\end{equation}
On the periodic domain used here, the vorticity determines the velocity only
up to the addition of a spatially uniform vector, since adding such a vector
does not change \(\omega=\nabla\times u\).  We therefore write
\begin{equation}
        u(x,t)
        =
        \bar u(t)+u'(x,t),
        \qquad
        \bar u(t)
        =
        \frac{1}{|M|}\int_M u\,dV_M,
        \qquad
        \int_Mu'\,dV_M=0 .
\end{equation}
The periodic Biot--Savart operator reconstructs \(u'\) from \(\omega\), while
the spatially uniform component \(\bar u\) must be specified independently.
Once \(\bar u\) is fixed, the full divergence-free velocity is uniquely
reconstructed as
\[
        u=\bar u+\mathcal B[\omega],
\]
where \(\mathcal B\) denotes the periodic Biot--Savart operator.  The reduced
field content is therefore
\begin{equation}
        \boxed{
        \Omega=du^\flat,
        \qquad
        \partial_t\Omega+\mathcal L_u\Omega=0,
        \qquad
        H_{\rm E}[u]
        =
        \frac12\int_M|u|^2\,dV_M .
        }
        \label{eq:app_vorticity_field_summary}
\end{equation}

The geometric structure of Euler dynamics suggests a useful
parallel with non-Abelian gauge field theories
\cite{kambe_gauge,kambe_var,kambe}. In particular, the
appropriate comparison is with pure Yang--Mills theory,
without an additional matter sector. 
Both theories possess a non-Abelian symmetry structure.
In Euler theory, the material manifold $B$ plays,
relative to the physical space $M$, a role resembling
that of the internal space on which the gauge group
$\operatorname{SU}(N)$ acts in Yang--Mills theory.
The corresponding symmetry in incompressible Euler
theory is the volume-preserving realization of the
Aristotelian material-identity symmetry established
in Section~\ref{app:material_identity}, namely
the material-relabeling group $\operatorname{SDiff}(B)$,
whose Lie algebra consists of volume-preserving
vector fields with a generally non-vanishing Lie bracket.

At the Eulerian level, the momentum one-form $u^\flat$
and the vorticity two-form $\Omega=du^\flat$ provide
a geometric potential--field-strength correspondence
that resembles the connection--curvature pair of
Yang--Mills theory.
In the pure fluid system, vorticity is transported by
the fluid velocity, which is itself reconstructed from
the vorticity distribution through the Biot--Savart law
\cite{majda,wumazhou,saffman_vortex_dynamics}, subject to the prescribed
boundary and harmonic data. The dynamics therefore closes
within the fluid field itself, without introducing an
additional matter sector.

An important consequence of this organization is that
strain is not an independent fundamental dynamical
variable. It is a kinematically derived field, obtained
from the symmetric part of the velocity gradient, and
therefore ultimately determined by the vorticity
distribution and its induced velocity.

\subsection{Hamiltonian--symplectic formulation of Euler dynamics}

The incompressible Euler equation derived above also admits a standard
Hamiltonian--symplectic formulation on the momentum orbits of the group
of volume-preserving diffeomorphisms
\cite{arnold,arnold_khesin,holm_marsden_ratiu,marsden_weinstein_1974,geomechanics}.
We recall the essential steps of this formulation because its symplectic
structure will subsequently be restricted to line-vorticity configurations.

The preceding subsections have established the Euler equation
$\partial_tu+(u\cdot\nabla)u=-\nabla p$, with $\nabla\cdot u=0$,
and its vorticity equation
$\partial_t\omega=\nabla\times(u\times\omega)$, where
$\omega=\nabla\times u$. The kinetic energy per unit constant density,
$H_{\rm E}[u]=\tfrac12\int_M|u|^2\,dV_M$, was also identified there.
Our purpose here is to explain how this same Euler evolution is generated
by $H_{\rm E}$ through an established symplectic structure.

Two spaces must be distinguished. The fields $u(x)$ and the
incompressible virtual displacements $\xi(x)$ and $\chi(x)$ are defined
on the \emph{physical domain} $M=T^3$. By contrast, a point of the
\emph{momentum phase space} represents a complete momentum-field
configuration $[m]$, where $m=u^\flat$ and square brackets identify
one-forms differing by a gradient. Such gradients have zero pairing
with divergence-free displacements. A displacement $\xi$ on $M$
induces a change $\delta_\xi[m]=-[\mathcal L_\xi m]$ of the
\emph{whole momentum field}; likewise for $\chi$.

The Lie bracket of these physical-space displacements is
$[\xi,\chi]=(\xi\cdot\nabla)\chi-(\chi\cdot\nabla)\xi$.
To see its role in momentum mechanics, associate with each displacement
the scalar momentum observable
$J_\xi([m])=\int_M m(\xi)\,dV_M$.
The established \emph{Lie--Poisson bracket} is a bracket on such scalar
functions of the momentum field; on these observables it reads
\[
\boxed{\displaystyle
\{J_\xi,J_\chi\}_{\rm LP}=-J_{[\xi,\chi]} .}
\]
Thus the Lie bracket acts on displacement fields, whereas the
Lie--Poisson bracket acts on scalar momentum observables. Fix a momentum
configuration $[m]$. Its \emph{momentum orbit} is the family of configurations
connected to it by volume-preserving rearrangements; the variations
$\delta_\xi[m]$ are tangent directions to this orbit. A \emph{symplectic
structure} on the orbit is a closed, antisymmetric and nondegenerate
two-form, assigning a scalar to each pair of tangent variations.
The established \emph{Kirillov--Kostant--Souriau} (KKS) result supplies
precisely this two-form:
\begin{equation}
\boxed{\displaystyle
\varpi_{[m]}(\delta_\xi[m],\delta_\chi[m])
=-\int_M m([\xi,\chi])\,dV_M .}
\label{eq:app_euler_momentum_symplectic_form}
\end{equation}
The right-hand side pairs momentum with the Lie bracket of two
physical-space displacements. The left-hand side is the same scalar,
expressed as a two-form acting on the corresponding \emph{momentum-field
variations}. The KKS form is antisymmetric, closed and nondegenerate
on the orbit; it supplies the symplectic structure, but does not alone
select the motion.

The connection to the Euler equation is the established
\emph{kinetic-energy identity}, valid for every admissible $\chi$:
\begin{equation}
\boxed{\displaystyle
 dH_{\rm E}[\delta_\chi[m]]
 =-\int_M m([u,\chi])\,dV_M
 =\varpi_{[m]}(\delta_u[m],\delta_\chi[m]).}
\label{eq:app_euler_orbit_hamiltonian_differential}
\end{equation}
The Hamiltonian vector field $X_{H_{\rm E}}$ is defined by
$\varpi_{[m]}(X_{H_{\rm E}},\delta_\chi[m])=
dH_{\rm E}[\delta_\chi[m]]$ for every admissible $\chi$.
Comparison with the identity above therefore gives
\[
\varpi_{[m]}(X_{H_{\rm E}}-\delta_u[m],\delta_\chi[m])=0
\qquad\text{for every admissible }\chi.
\]
Because these variations span the tangent directions to the orbit and
the KKS form is nondegenerate, necessarily
$X_{H_{\rm E}}=\delta_u[m]=-[\mathcal L_u m]$.
Therefore $\partial_t[m]=X_{H_{\rm E}}=-[\mathcal L_u m]$.
This is an equality of momentum classes: it says that
$\partial_t m+\mathcal L_u m=d\phi$ for some scalar $\phi$, not
that the pressure gradient is part of $m$. Since
$\mathcal L_u m=((u\cdot\nabla)u)^\flat+d(|u|^2/2)$,
we recover exactly the Euler vector equation
$\partial_tu+(u\cdot\nabla)u=-\nabla p$, with
$p=|u|^2/2-\phi$ determined by incompressibility.
Its Hamiltonian--symplectic representation is
\begin{equation}
\boxed{\displaystyle
\varpi_{[m]}(\partial_t[m],\delta_\chi[m])
=dH_{\rm E}[\delta_\chi[m]].}
\label{eq:app_euler_momentum_hamilton_equation}
\end{equation}
The scalar equality holds for \emph{every} admissible $\chi$;
together with nondegeneracy this determines the momentum-field
velocity $\partial_t[m]$, rather than merely equating two scalars.

Finally, for the vorticity variable needed in
Section~\ref{app:euler_derived_vortex_mechanics}, the variation
is $\delta_\xi\omega=\nabla\times(\xi\times\omega)$ and the same
symplectic structure becomes
\begin{equation}
\boxed{\displaystyle
\varpi_\omega(\delta_\xi\omega,\delta_\chi\omega)
=\int_M\omega\cdot(\xi\times\chi)\,dV_M .}
\label{eq:app_euler_vorticity_symplectic_form}
\end{equation}
Its equation is $\varpi_\omega(\partial_t\omega,\delta\omega)
=dH_{\rm E}[\delta\omega]$. As explained above, Biot--Savart
reconstructs the spatially varying component $u-\bar u$ from
$\omega$; the mean velocity $\bar u$ is specified separately.
This vorticity two-form is the structure restricted to line-vortex
configurations in Section~\ref{app:euler_derived_vortex_mechanics}.

Having completed the Eulerian Hamiltonian--symplectic
formulation, we now turn to its restriction to
circulation-carrying line-vortex configurations.
This restriction provides the Hamiltonian and
presymplectic structures from which we derive
the reduced vortex-filament action.

\section{Reduced action for classical line-vortex configurations}
\label{app:euler_derived_vortex_mechanics}

The purpose of this section is to derive the reduced
vortex-filament action from the Eulerian Hamiltonian
equation of motion, expressed in vorticity variables:
\begin{equation}
\varpi_\omega(\partial_t\omega,\delta_\xi\omega)
=dH_E[\delta_\xi\omega].
\label{eq:euler_symplectic_equation_for_filaments}
\end{equation}
We express both sides of this equation in the coordinates
of circulation-carrying line vortices, obtaining the
Hamiltonian--presymplectic equation of motion for vortex
contours and the corresponding regularized Biot--Savart
Hamiltonian. To establish the variational formulation
of this dynamics and subsequently examine Galilei
covariance at the action level, we then proceed to
construct an action whose stationarity reproduces
the filament equation. The Rasetti--Regge term supplies
the presymplectic contribution, while the negative
time integral of the filament Hamiltonian supplies
the Hamiltonian contribution. Variation of the resulting
action recovers the regularized Biot--Savart contour
dynamics, with the arbitrary tangential motion identified
with the Aristotelian material-redesignation freedom
of the Eulerian field theory. Finally, we decompose
the filament Hamiltonian into local and nonlocal
contributions and substitute their variations into
the equations of motion. The nonlocal contribution
yields a Magnus--Kutta--Joukowski-type relative-velocity
term, while the local contribution, under the
local-induction approximation, takes the form of an
effective vortex line tension.

\subsection{Hamiltonian--symplectic equation in line-vortex form}
\label{app:euler_derived_hamiltonian}

We first address the Hamiltonian side of
Eq.~\eqref{eq:euler_symplectic_equation_for_filaments}.
The Euler kinetic Hamiltonian per unit density was established
in Section~\ref{app:euler_geometry},
Eq.~\eqref{eq:app_reduced_euler_hamiltonian}.
With the spatially uniform mean velocity treated separately, as
explained there, the vorticity-generated divergence-free velocity
is reconstructed through the Biot--Savart law. The corresponding
Hamiltonian, expressed as a functional of vorticity, is
\begin{equation}
        H[\omega]
        =
        \frac12\int_M|u[\omega]|^2\,d^3x .
        \label{eq:vorticity_hamiltonian}
\end{equation}
To perform the Hamiltonian restriction, we first represent
vorticity by circulation-carrying line sources.

An oriented vortex configuration consists of smooth closed contours
\[
        X_\alpha(\sigma,t),
        \qquad
        \alpha=1,\ldots,N,
\]
carrying circulations \(\Gamma_\alpha\).  The parameter \(\sigma\)
is arbitrary and orientation preserving, and
\[
        X'_\alpha=\partial_\sigma X_\alpha,
        \qquad
        ds_\alpha=|X'_\alpha|\,d\sigma .
\]
The corresponding line-supported vorticity current is
\begin{equation}
        \omega_X(x)
        =
        \sum_\alpha\Gamma_\alpha
        \int
        X'_\alpha(\sigma)\,
        \delta\!\left(x-X_\alpha(\sigma)\right)d\sigma .
        \label{eq:singular_filament_current_for_symplectic_form}
\end{equation}

The Kelvin--Helmholtz vortex theorem establishes that, under smooth
incompressible Euler motion, vortex lines are material lines: they
move with the fluid and remain constituted by the same material
points as they stretch and deform.

To regularize the Biot--Savart interaction, we convolve the singular
line-vorticity distribution with a fixed smooth, normalized, even
smoothing kernel \(\zeta_\epsilon\), defining
\begin{equation}
        \omega_\epsilon(x)
        =
        \zeta_\epsilon*\omega_X
        =
        \sum_\alpha\Gamma_\alpha
        \int
        X'_\alpha(\sigma)\,
        \zeta_\epsilon
        \!\left(x-X_\alpha(\sigma)\right)d\sigma .
        \label{eq:regularized_vorticity_current}
\end{equation}
This smoothing is an analytical regularization of the interaction;
it does not replace the line vortices by physical vortex tubes of
finite core size.

In free space let
\[
        G_0(r)=\frac{1}{4\pi r},
        \qquad
        -\Delta G_0=\delta .
\]
The regularized vector potential is obtained by convolving the
smoothed vorticity with this Green function:
\[
        A_\epsilon
        =G_0*\omega_\epsilon
        =G_0*(\zeta_\epsilon*\omega_X)
        =(G_0*\zeta_\epsilon)*\omega_X .
\]
Thus the regularized Green function is
\[
        G_\epsilon(x)
        =(G_0*\zeta_\epsilon)(x)
        =\int_{\mathbb R^3}
        G_0(x-y)\zeta_\epsilon(y)\,d^3y .
\]
Consequently,
\begin{equation}
        -\Delta A_\epsilon=\omega_\epsilon,
        \qquad
        \nabla\cdot A_\epsilon=0,
        \qquad
        u_\epsilon=\nabla\times A_\epsilon .
        \label{eq:velocity_green_kernel}
\end{equation}
Equivalently,
\begin{equation}
        u_\epsilon(x)
        =
        \sum_\beta\Gamma_\beta
        \int
        \nabla G_\epsilon
        \!\left(x-X_\beta(\sigma')\right)
        \times X'_\beta(\sigma')\,d\sigma' .
        \label{eq:regularized_biot_savart_velocity}
\end{equation}
This is the regularized Biot--Savart velocity used in the vortex
dynamics
\cite{cottet_koumoutsakos,winckelmans_leonard_jcp_1993}.

For smooth, sufficiently localized vorticity in free space, the
Euler Hamiltonian admits the equivalent Green-function representation
\cite{cottet_koumoutsakos}:
\[
        H[\omega]
        =\frac12\int_{\mathbb R^3}
        \omega(x)\cdot(G_0*\omega)(x)\,d^3x .
\]
For the singular line current, the unregularized Green-function
pairing is generally divergent because the corresponding vector
potential is singular on the supporting contours. Replacing \(G_0\)
with \(G_\epsilon\) gives a vector potential
\(A_\epsilon=G_\epsilon*\omega_X\) that is regular on those
contours. The line current may therefore act on this potential as a
distribution: the vortex Hamiltonian is the well-defined pairing
\begin{equation}
\begin{aligned}
H_\epsilon[X]
&=\frac12\bigl\langle\omega_X,G_\epsilon*\omega_X\bigr\rangle
\\
&=\frac12\sum_{\alpha,\beta}\Gamma_\alpha\Gamma_\beta
\iint X'_\alpha(\sigma)\cdot X'_\beta(\sigma')\,
G_\epsilon\!\bigl(X_\alpha(\sigma)-X_\beta(\sigma')\bigr)
\,d\sigma\,d\sigma'.
\end{aligned}
\label{eq:regularized_biot_savart_hamiltonian}
\end{equation}

For a periodic box of side \(L\), we use the zero-winding sector of
the periodic action specified in Section~\ref{app:galilean},
Eq.~\eqref{eq:gal_zero_winding}. Each contour then has a closed
Euclidean lift, so the periodized unregularized line current
\(\omega_L\) has zero spatial mean,
\(\widehat\omega_L(0)=0\). As established in
Section~\ref{app:galilean}, the
converse is not true: in general,
\[
        \widehat\omega_L(0)
        =L\sum_\alpha\Gamma_\alpha w_\alpha,
\]
and this zero mode can vanish through circulation-weighted
cancellation of nonzero individual winding vectors \(w_\alpha\).
This weaker condition suffices for periodic source--field solvability,
but not for the periodic action employed here: for individually
wrapped contours, the ordinary Euclidean impulse entering that action
is ambiguous under changes of periodic representative, as established
in Section~\ref{app:galilean},
Eq.~\eqref{eq:gal_impulse_representative_change}.
The zero-winding restriction ensures that this impulse is well defined.

For nonzero Fourier modes, let
\[
        \widehat\omega_{\epsilon,L}(k)
        =
        g_\epsilon(k)\widehat\omega_L(k),
        \qquad k\neq0 .
\]
Here \(g_\epsilon(k)\) is the Fourier transform of the smoothing
kernel \(\zeta_\epsilon\) introduced above, evaluated at the
periodic wavevectors:
\[
        g_\epsilon(k)
        =\widehat{\zeta_\epsilon}(k)
        =\int_{\mathbb R^3}
        \zeta_\epsilon(x)e^{-ik\cdot x}\,d^3x,
        \qquad k\in(2\pi/L)\mathbb Z^3.
\]
For \(k\neq0\), the Fourier multiplier of the regularized Green
function is \(g_\epsilon(k)/|k|^2\). Consequently,
\[
        \widehat u_\epsilon(k)
        =
        g_\epsilon(k)
        \frac{ik\times\widehat\omega_L(k)}{|k|^2},
\]
and the interaction Hamiltonian takes the Fourier representation
\[
        H_\epsilon[X]
        =
        \frac{1}{2L^3}
        \sum_{k\neq0}
        \frac{
        g_\epsilon(k)
        |\widehat\omega_L(k)|^2
        }{|k|^2}.
\]

The symplectic side follows from the Euler vorticity form
established in Section~\ref{app:euler_geometry},
Eq.~\eqref{eq:app_euler_vorticity_symplectic_form}.
We restrict this form to the line-vorticity current
in Eq.~\eqref{eq:singular_filament_current_for_symplectic_form}.
For two smooth contour variations $\delta_1X$ and $\delta_2X$,
choose admissible Eulerian virtual-displacement fields $\xi$ and
$\chi$, respectively, that are smooth and divergence-free in
neighbourhoods of the contours and whose restrictions satisfy
\begin{equation}
\begin{aligned}
        \xi\!\left(X_\alpha(\sigma)\right)
        &=\delta_1X_\alpha(\sigma),\\
        \chi\!\left(X_\alpha(\sigma)\right)
        &=\delta_2X_\alpha(\sigma).
\end{aligned}
\label{eq:filament_divfree_extension}
\end{equation}
Substituting the line-vorticity current from
Eq.~\eqref{eq:singular_filament_current_for_symplectic_form}
into the Euler symplectic form and evaluating the spatial
integral gives
\begin{equation}
\begin{aligned}
\varpi_{\rm fil}(\delta_1X,\delta_2X)
&=\int_M \omega_X(x)\cdot
  [\xi(x)\times\chi(x)]\,dV_M(x)\\
&=\sum_\alpha\Gamma_\alpha
  \int d\sigma\int_M dV_M(x)\,
  X'_\alpha(\sigma)\cdot
  [\xi(x)\times\chi(x)]
  \delta\!\left(x-X_\alpha(\sigma)\right)\\
&=\sum_\alpha\Gamma_\alpha
  \int X'_\alpha\cdot
  [\xi(X_\alpha)\times\chi(X_\alpha)]\,d\sigma\\
&=\sum_\alpha\Gamma_\alpha
  \int X'_\alpha\cdot
  (\delta_1X_\alpha\times\delta_2X_\alpha)\,d\sigma.
\end{aligned}
\label{eq:filament_symplectic_form}
\end{equation}
This is the vortex-filament coadjoint-orbit form obtained
by Marsden and Weinstein \cite{marsden_weinstein_1983},
viewed here as a presymplectic form on parametrized
contour configurations. For regular contours its null
directions are exactly the tangential variations
\[
        \delta X_\alpha=f_\alpha(\sigma)X'_\alpha,
\]
which correspond to geometric reparametrizations leaving the
contours themselves unchanged.

Together, the interaction Hamiltonian
\eqref{eq:regularized_biot_savart_hamiltonian} and the
presymplectic form \eqref{eq:filament_symplectic_form} give the
line-vortex restriction of the Euler Hamiltonian--symplectic equation
\eqref{eq:euler_symplectic_equation_for_filaments}:
\[
\varpi_{\rm fil}(\dot X,\delta X)
= dH_\epsilon[X][\delta X].
\]

\subsection{Variational formulation and Biot--Savart vortex dynamics}
\label{app:euler_derived_variational}

\subsubsection{Construction of the reduced action}

Subsection~\ref{app:euler_derived_hamiltonian} established the
Hamiltonian--presymplectic equation
of motion for line-vortex contours,
\[
\varpi_{\rm fil}(\dot X,\delta X)=dH_\epsilon[\delta X],
\]
with Hamiltonian \eqref{eq:regularized_biot_savart_hamiltonian}
and presymplectic form \eqref{eq:filament_symplectic_form}.
This equation already determines the contour dynamics, up to the
tangential null directions of the presymplectic form. Its explicit
contour equations could be obtained directly by evaluating the
Hamiltonian differential, without introducing an action.

Our purpose in this subsection is instead to derive the
line-vortex action employed in the Rasetti--Regge formulation
and its subsequent developments \cite{rasetti_regge,speliotopoulos},
rather than introduce that action as an independent postulate.
We therefore seek an action whose stationary variation reproduces
the Hamiltonian--presymplectic equation displayed above. We then
apply Hamilton's principle to the derived action and recover the
explicit contour dynamics.

Specifically, for an arbitrary contour history and variations
vanishing at the initial and final times, the sought action must
have the first variation
\[
\delta S_{\rm red}
=\int_{t_i}^{t_f}\!\left\{
\varpi_{\rm fil}(\dot X,\delta X)
-dH_\epsilon[\delta X]\right\}dt .
\]
Stationarity will then reproduce the Hamiltonian--presymplectic
equation.
The negative time integral of the Hamiltonian supplies the second
contribution because
\[
\delta\!\left(-\int_{t_i}^{t_f}H_\epsilon[X]dt\right)
=-\int_{t_i}^{t_f}dH_\epsilon[\delta X]dt .
\]
It remains to construct an action term whose variation supplies
the presymplectic contribution. We therefore seek a one-form
\(\Theta\) on contour configuration space satisfying
\[
d\Theta=-\varpi_{\rm fil}.
\]
The reason for this condition is the variation identity
\[
\delta\int_{t_i}^{t_f}\Theta_X(\dot X)\,dt
=\left[\Theta_X(\delta X)\right]_{t_i}^{t_f}
+\int_{t_i}^{t_f}(d\Theta)_X(\delta X,\dot X)\,dt.
\]
Using $d\Theta=-\varpi_{\rm fil}$ and the antisymmetry of the
presymplectic form,
\[
(d\Theta)_X(\delta X,\dot X)
=-\varpi_{\rm fil}(\delta X,\dot X)
=\varpi_{\rm fil}(\dot X,\delta X).
\]
The endpoint term vanishes for the stated variations. Thus a
potential $\Theta$ with this exterior derivative supplies the
required first-order contribution to the action.

We first construct the potential using Euclidean coordinates
for the contours. After assembling the complete action we will
check that its equations of motion are independent of the
Euclidean lifts chosen in the periodic domain $\mathbb T^3$.

Consider the candidate one-form with an undetermined
coefficient $c$,
\[
\Theta^{(c)}_X(\delta X)
=c\sum_\alpha\Gamma_\alpha\int
X_\alpha\cdot(X'_\alpha\times\delta X_\alpha)\,d\sigma.
\]
For two commuting contour variations $\delta_1X$ and
$\delta_2X$, differentiation of the three factors under
the integral and antisymmetrization give
\[
\begin{aligned}
(d\Theta^{(c)})_X(\delta_1X,\delta_2X)
&=\delta_1\Theta^{(c)}_X(\delta_2X)
 -\delta_2\Theta^{(c)}_X(\delta_1X)\\
&=c\sum_\alpha\Gamma_\alpha\int
 \Big[\delta_1X_\alpha\cdot
       (X'_\alpha\times\delta_2X_\alpha)
     -\delta_2X_\alpha\cdot
       (X'_\alpha\times\delta_1X_\alpha)\\
&\hspace{5em}
     +X_\alpha\cdot
       (\delta_1X'_\alpha\times\delta_2X_\alpha
       -\delta_2X'_\alpha\times\delta_1X_\alpha)
 \Big]d\sigma\\
&=c\sum_\alpha\Gamma_\alpha\int
 \Big[-2X'_\alpha\cdot
       (\delta_1X_\alpha\times\delta_2X_\alpha)
       +X_\alpha\cdot\partial_\sigma
       (\delta_1X_\alpha\times\delta_2X_\alpha)
 \Big]d\sigma\\
&=c\sum_\alpha\Gamma_\alpha\int
 \Big[-2X'_\alpha\cdot
       (\delta_1X_\alpha\times\delta_2X_\alpha)
       -X'_\alpha\cdot
       (\delta_1X_\alpha\times\delta_2X_\alpha)
 \Big]d\sigma\\
&=-3c\,\varpi_{\rm fil}(\delta_1X,\delta_2X).
\end{aligned}
\]
In the second displayed line the product rule acts on $X_\alpha$
and $X'_\alpha$; the third uses the scalar triple-product
identity and the product rule for a cross product. The fourth
follows by integration by parts around each closed contour,
with vanishing boundary contribution. The coefficients $-2$
and $-1$ thus combine into $-3$. The required condition
$d\Theta=-\varpi_{\rm fil}$ fixes $c=1/3$, giving
\[
\Theta_X(\delta X)
=\sum_\alpha\frac{\Gamma_\alpha}{3}\int
X_\alpha\cdot(X'_\alpha\times\delta X_\alpha)\,d\sigma.
\]

Evaluating the potential on the temporal contour velocity and
integrating in time gives, for one contour,
\begin{equation}
\begin{aligned}
S_{\Theta}[X]
&=\int_{t_i}^{t_f}\Theta_X(\dot X)\,dt\\
&=\frac{\Gamma}{3}\int_{t_i}^{t_f}\!dt\int
X\cdot(X'\times\dot X)\,d\sigma .
\end{aligned}
\label{eq:rr_action}
\end{equation}
We recognize the expression derived above as the
Rasetti--Regge first-order term
\(S_{\rm RR}=S_{\Theta}\)
\cite{rasetti_regge,holm_stechmann_2004}.
Using \(d\Theta=-\varpi_{\rm fil}\), the variation of this term
is
\[
\begin{aligned}
\delta S_{\rm RR}
&=\left[\Theta_X(\delta X)\right]_{t_i}^{t_f}
 +\int_{t_i}^{t_f}(d\Theta)_X(\delta X,\dot X)\,dt\\
&=\left[\Theta_X(\delta X)\right]_{t_i}^{t_f}
 +\int_{t_i}^{t_f}\varpi_{\rm fil}(\dot X,\delta X)\,dt.
\end{aligned}
\]
Combining the first-order term derived above with the negative
time integral of the interaction Hamiltonian, we obtain the
complete line-vortex action,
\begin{equation}
S_{\rm red}[X]
=\sum_\alpha\frac{\Gamma_\alpha}{3}
 \int_{t_i}^{t_f}\!dt\int
 X_\alpha\cdot(X'_\alpha\times\dot X_\alpha)\,d\sigma
 -\int_{t_i}^{t_f}H_\epsilon[X]\,dt .
\label{eq:reduced_line_vortex_action}
\end{equation}

\subsubsection{Periodic lifts and Galilei covariance}

The potential and first-order action have been constructed
using Euclidean contour coordinates. Since the physical vortex
dynamics takes place on $\mathbb T^3$, we must verify that the
complete action gives the same equations of motion for any
Euclidean lift of a periodic contour. As established in
Section~\ref{app:galilean}, in the zero-winding sector considered
here a contour in $\mathbb T^3$ has a closed continuous lift to
the covering space $\mathbb R^3$. Different lifts are obtained
by translating the entire curve through a periodic lattice vector
$c_\alpha\in L\mathbb Z^3$.

Under a change of Euclidean lift
$X_\alpha\mapsto X_\alpha+c_\alpha$, with
$c_\alpha$ a constant lattice vector, the finite change in the
Rasetti--Regge action (rather than its first variation) is
\[
\begin{aligned}
\Delta_{\rm lift}S_{\rm RR}
&\equiv S_{\rm RR}[X+c]-S_{\rm RR}[X]\\
&=\sum_\alpha\frac{\Gamma_\alpha}{3}
 c_\alpha\cdot\int_{t_i}^{t_f}\!dt\int
 X'_\alpha\times\dot X_\alpha\,d\sigma\\
&=-\sum_\alpha\frac{\Gamma_\alpha}{6}
 c_\alpha\cdot\left[
 \int X_\alpha\times X'_\alpha\,d\sigma
 \right]_{t_i}^{t_f}.
\end{aligned}
\]
The second equality follows by differentiating the closed-contour
integral in time and integrating its second term by parts in
$\sigma$. The Hamiltonian contribution is unchanged by the same
translations: each tangent $X'_\alpha$ is unchanged, and the
periodic kernel in the double-integral Hamiltonian obeys
\[
G_\epsilon(X_\alpha+c_\alpha-X_\beta-c_\beta)
=G_\epsilon(X_\alpha-X_\beta).
\]
Hence the change in the \emph{complete} action is exactly the
temporal endpoint term $\Delta_{\rm lift}S_{\rm RR}$ displayed
above. Its variation vanishes when the initial and final contours
are fixed. The equations of motion derived from the reduced action
are therefore independent of the chosen Euclidean lifts.

Section~\ref{app:galilean} also establishes Galilei covariance of
the periodic vortex formulation. With the spatially uniform
velocity mode and its coupling to vortex impulse included, the
completed action changes under Galilei boosts only by a temporal
endpoint term. Its equations of motion are therefore Galilei
invariant.

\subsubsection{Hamiltonian contour equations}

Varying the complete reduced action \eqref{eq:reduced_line_vortex_action} gives
\[
\delta S_{\rm red}
=\left[\Theta_X(\delta X)\right]_{t_i}^{t_f}
+\int_{t_i}^{t_f}
\left\{\varpi_{\rm fil}(\dot X,\delta X)
 -dH_\epsilon[\delta X]\right\}dt .
\]
For fixed temporal endpoints, stationarity therefore yields
\begin{equation}
\sum_\alpha\Gamma_\alpha\int
\delta X_\alpha\cdot
 (X'_\alpha\times\dot X_\alpha)\,d\sigma
=dH_\epsilon[\delta X].
\label{eq:filament_hamilton_equation}
\end{equation}

To evaluate the Hamiltonian differential on contour variations,
recall from Subsection~\ref{app:euler_derived_hamiltonian}
that the regularized vector potential is
\[
A_\epsilon(x)
=(G_\epsilon*\omega_X)(x)
=\sum_\alpha\Gamma_\alpha\int
G_\epsilon\!\left(x-X_\alpha(\sigma)\right)
X'_\alpha(\sigma)\,d\sigma .
\]
Since the regularized Green operator \(G_\epsilon\) is
independent of the vortex configuration and self-adjoint with
respect to the \(L^2\) inner product, the variation of the
quadratic Hamiltonian gives
\begin{equation}
\delta H_\epsilon
=\int A_\epsilon\cdot\delta\omega_X\,d^3x .
\label{eq:hamiltonian_variation_self_adjoint}
\end{equation}
For an admissible contour variation
\(\delta X_\alpha=\xi(X_\alpha)\), the Eulerian variation
established in Section~\ref{app:euler_geometry} restricts to
the line current as
\[
\delta\omega_X=\nabla\times(\xi\times\omega_X).
\]
Integration by parts therefore yields
\begin{align}
\delta H_\epsilon
&=\int A_\epsilon\cdot
\nabla\times(\xi\times\omega_X)\,d^3x
\nonumber\\
&=\int u_\epsilon\cdot(\xi\times\omega_X)\,d^3x .
\label{eq:hamiltonian_variation_velocity_form}
\end{align}
Evaluation on the line current gives
\begin{equation}
dH_\epsilon[\delta X]
=\sum_\alpha\Gamma_\alpha\int
\delta X_\alpha\cdot
\left(X'_\alpha\times u_\epsilon(X_\alpha)\right)\,d\sigma .
\label{eq:biot_savart_hamiltonian_differential}
\end{equation}

The functional derivative is defined by
\[
dH_\epsilon[\delta X]
=\sum_\alpha\int
\frac{\delta H_\epsilon}{\delta X_\alpha}
\cdot\delta X_\alpha\,d\sigma .
\]
Comparison with Eq.~\eqref{eq:biot_savart_hamiltonian_differential}
identifies
\(\delta H_\epsilon/\delta X_\alpha
=\Gamma_\alpha X'_\alpha\times u_\epsilon(X_\alpha)\).
Substitution into Eq.~\eqref{eq:filament_hamilton_equation}
gives
\[
\sum_\alpha\Gamma_\alpha\int
\delta X_\alpha\cdot\left[
X'_\alpha\times(\dot X_\alpha-u_\epsilon(X_\alpha))
\right]d\sigma=0.
\]
Since the variations are arbitrary, the fundamental lemma of
the calculus of variations gives the pointwise contour equation
\begin{equation}
\Gamma_\alpha X'_\alpha\times\dot X_\alpha
=\frac{\delta H_\epsilon}{\delta X_\alpha}
=\Gamma_\alpha X'_\alpha\times u_\epsilon(X_\alpha).
\label{eq:vortex_hamilton_equation_local_form}
\end{equation}
Equivalently,
\begin{equation}
X'_\alpha\times
\left(\dot X_\alpha-u_\epsilon(X_\alpha)\right)=0,
\label{eq:line_vortex_euler_lagrange}
\end{equation}
whose general solution for each regular contour is
\begin{equation}
\dot X_\alpha
=u_\epsilon(X_\alpha)
+\lambda_\alpha(\sigma,t)X'_\alpha .
\label{eq:line_vortex_motion}
\end{equation}

\subsubsection{Aristotelian redesignation and material advection}

The velocity \(u_\epsilon(X_\alpha)\) is the full Eulerian
fluid velocity, including its tangential component.
Section~\ref{app:material_identity} establishes the Aristotelian
material-identity symmetry, while Section~\ref{app:euler_geometry}
derives the Euler vorticity Lie-transport equation
\eqref{eq:app_reduced_vorticity_transport}. This equation
expresses the Kelvin--Helmholtz material transport of vorticity
by the Eulerian flow. For line-supported vorticity, it implies
the material transport of line vortices. Consequently, freedom
to redesignate material identities induces a corresponding freedom
to redesignate points on the vortex contours.

This inherited vortex-redesignation freedom also applies
during their evolution: $\sigma$ need not remain a fixed
material label. The term $\lambda_\alpha X'_\alpha$ is
precisely the time-dependent kinematic manifestation of the
inherited Aristotelian symmetry, rather than an additional
physical fluid velocity.

Explicitly, a smooth, time-dependent, orientation-preserving
redesignation acts as
\[
\widetilde X_\alpha(\sigma,t)
=X_\alpha(\chi_\alpha(\sigma,t),t).
\]
The two parametrizations describe exactly the same spatial
contour at each time; only the correspondence between parameter
values and spatial positions is changed. Differentiating the
reparametrized contour with respect to $t$ at fixed $\sigma$,
and with respect to $\sigma$ at fixed $t$, gives
\[
\begin{aligned}
\partial_t\widetilde X_\alpha
&=(\dot X_\alpha)\circ\chi_\alpha
 +(X'_\alpha)\circ\chi_\alpha\,\partial_t\chi_\alpha,\\
\partial_\sigma\widetilde X_\alpha
&=(X'_\alpha)\circ\chi_\alpha\,\partial_\sigma\chi_\alpha.
\end{aligned}
\]
The second relation is the purely geometrical reparametrization
encountered in Subsection~\ref{app:euler_derived_hamiltonian}.
It describes a change of contour
parameter at fixed time, without any physical motion of the contour.
Substituting Eq.~\eqref{eq:line_vortex_motion} into the first
expression and using the second to identify the tangent in the
new parametrization, we obtain
\[
\widetilde\lambda_\alpha
=\frac{\lambda_\alpha\circ\chi_\alpha
      +\partial_t\chi_\alpha}{\partial_\sigma\chi_\alpha}.
\]
Choosing \(\partial_t\chi_\alpha
=-\lambda_\alpha\circ\chi_\alpha\) sets
\(\widetilde\lambda_\alpha=0\), so the same evolving contour
may be represented by
\[
\partial_t\widetilde X_\alpha
=u_\epsilon(\widetilde X_\alpha).
\]
We have thus shown that the arbitrary tangential term permitted
by the Hamiltonian--presymplectic equation can always be eliminated
by a time-dependent contour redesignation. The resulting evolution
is precisely the material advection of line vortices by the full
Eulerian velocity, as required by the Kelvin--Helmholtz transport
law. The additional tangential term therefore expresses the
inherited Aristotelian redesignation freedom, rather than an
independent physical motion.

Taking the normal projection of Eq.~\eqref{eq:line_vortex_motion}
gives
\begin{equation}
\dot X_\alpha^{\,\perp}
=u_\epsilon^{\,\perp}(X_\alpha).
\label{eq:normal_vortex_motion}
\end{equation}
The mathematical source of the freedom left in
Eq.~\eqref{eq:line_vortex_motion} is the degeneracy of the
Rasetti--Regge presymplectic term. Indeed,
\[
\begin{aligned}
\varpi_{\rm fil}(\dot X+\lambda X',\delta X)
&=\varpi_{\rm fil}(\dot X,\delta X)
 +\varpi_{\rm fil}(\lambda X',\delta X)\\
&=\varpi_{\rm fil}(\dot X,\delta X),
\end{aligned}
\]
since tangential arguments lie in $\ker\varpi_{\rm fil}$.
Thus the Rasetti--Regge contribution to the equation of
motion cannot distinguish velocities differing by this term.

\subsubsection{Local and nonlocal Hamiltonian contributions}

We next derive familiar vortex-dynamical equations, including
the Magnus--Kutta--Joukowski balance and the effective line-tension
description discussed in the literature \cite{oswald_rheophysics},
directly from the reduced Hamiltonian--presymplectic theory.
Our purpose is to identify the mathematical origin and physical
meaning of the terms appearing in these equations. To this end,
we first decompose the interaction Hamiltonian into local and
nonlocal contributions.

For a closed contour $\alpha$ of total arclength
$\mathcal L_\alpha=\oint ds_\alpha$, let $s,s'\in
[0,\mathcal L_\alpha)$ denote arclength positions. We define
their intrinsic separation by
\[
d_\alpha(s,s')=\min\bigl\{|s-s'|,
\mathcal L_\alpha-|s-s'|\bigr\},
\]
namely the length of the shorter of the two connecting arcs along
the contour. Choosing a positive arclength scale $\ell$, we call
an interaction local when $d_\alpha(s,s')<\ell$; the neighbourhood
of $s$ is thus
\[
\mathcal N_{\alpha,\ell}(s)
=\{s':d_\alpha(s,s')<\ell\}.
\]
To apply this definition, recall the double-integral Hamiltonian
of Subsection~\ref{app:euler_derived_hamiltonian}, now written
in arclength form:
\[
H_\epsilon[X]
=\frac12\sum_{\alpha,\beta}\Gamma_\alpha\Gamma_\beta
\int\!\int
T_\alpha(s)\cdot T_\beta(s')\,
G_\epsilon\bigl(X_\alpha(s)-X_\beta(s')\bigr)
\,ds\,ds',
\qquad T_\alpha=\frac{dX_\alpha}{ds}.
\]
With a specified sharp arclength cutoff, the local part is
\[
\begin{aligned}
H_{\rm loc}^{(\ell)}[X]
={}&\frac12\sum_\alpha\Gamma_\alpha^2
\int\!\int_{d_\alpha(s,s')<\ell}
T_\alpha(s)\cdot T_\alpha(s')\\
&\hspace{2em}\times
G_\epsilon\bigl(X_\alpha(s)-X_\alpha(s')\bigr)
\,ds'\,ds ,
\end{aligned}
\]
and the complementary part is defined by
\[
H_{\rm nonloc}^{(\ell)}[X]
=H_\epsilon[X]-H_{\rm loc}^{(\ell)}[X].
\]
Thus the nonlocal part includes the remaining self-interactions
and interactions between distinct contours. The splitting is exact for a specified geometric
neighbourhood but is not unique: different choices of $\ell$
or of the cutoff convention produce different decompositions
of the same full Hamiltonian.

Since the decomposition is made at the Hamiltonian level, its
functional derivatives satisfy
\begin{equation}
\frac{\delta H_\epsilon}{\delta X_\alpha}
=\frac{\delta H_{\rm loc}^{(\ell)}}{\delta X_\alpha}
+\frac{\delta H_{\rm nonloc}^{(\ell)}}{\delta X_\alpha}.
\label{eq:local_nonlocal_force_split}
\end{equation}
Substituting Eq.~\eqref{eq:local_nonlocal_force_split} into
the Hamiltonian equation \eqref{eq:vortex_hamilton_equation_local_form}
gives
\[
\Gamma_\alpha X'_\alpha\times\dot X_\alpha
=\frac{\delta H_{\rm loc}^{(\ell)}}{\delta X_\alpha}
+\frac{\delta H_{\rm nonloc}^{(\ell)}}{\delta X_\alpha}.
\]
The full Hamiltonian and both contributions are invariant
under contour reparametrization, since the interaction
integrals and the neighbourhood condition use the arclength
geometry of the contours. In particular, let $\chi_\eta(\sigma)=\sigma+\eta
f_\alpha(\sigma)$ be an infinitesimal reparametrization of
contour $\alpha$, with the other contours held fixed. Invariance
gives
\[
\begin{aligned}
0&=dH_{\rm nonloc}^{(\ell)}[f_\alpha X'_\alpha]\\
 &=\left.\frac{d}{d\eta}
 H_{\rm nonloc}^{(\ell)}[X_\alpha\circ\chi_\eta]
 \right|_{\eta=0}\\
 &=\int\frac{\delta H_{\rm nonloc}^{(\ell)}}{\delta X_\alpha}
 \cdot\left.\partial_\eta
 (X_\alpha\circ\chi_\eta)\right|_{\eta=0}
 \,d\sigma\\
 &=\int f_\alpha X'_\alpha\cdot
 \frac{\delta H_{\rm nonloc}^{(\ell)}}{\delta X_\alpha}
 \,d\sigma.
\end{aligned}
\]
Because $f_\alpha$ is arbitrary,
\[
X'_\alpha\cdot
\frac{\delta H_{\rm nonloc}^{(\ell)}}{\delta X_\alpha}=0.
\]
The derivative is therefore transverse to the contour tangent.
We can define the transverse velocity contribution by
\[
u_{\rm nonloc}^{\perp}
=-\frac{X'_\alpha\times
 (\delta H_{\rm nonloc}^{(\ell)}/\delta X_\alpha)}
 {\Gamma_\alpha|X'_\alpha|^2},
\qquad
\frac{\delta H_{\rm nonloc}^{(\ell)}}{\delta X_\alpha}
=\Gamma_\alpha X'_\alpha\times u_{\rm nonloc}^{\perp}.
\]
Here $u_{\rm nonloc}$ may denote any velocity with this
transverse component. Its tangential component is not fixed
by the Hamiltonian differential; a physical fluid velocity,
when specified, may possess a tangential component.

Using the definition of $u_{\rm nonloc}$ in the decomposed
Hamiltonian equation above, we obtain
\[
\begin{aligned}
\Gamma_\alpha X'_\alpha\times\dot X_\alpha
&=\frac{\delta H_{\rm loc}^{(\ell)}}{\delta X_\alpha}
 +\Gamma_\alpha X'_\alpha\times u_{\rm nonloc}.
\end{aligned}
\]
Moving the nonlocal contribution to the left-hand side gives
\begin{equation}
\Gamma_\alpha X'_\alpha\times
\left(\dot X_\alpha-u_{\rm nonloc}(X_\alpha)\right)
=\frac{\delta H_{\rm loc}^{(\ell)}}{\delta X_\alpha}.
\label{eq:relative_velocity_local_force_balance}
\end{equation}

The left-hand side of Eq.~\eqref{eq:relative_velocity_local_force_balance}
resembles the transverse lift in the classical Magnus or
Kutta--Joukowski problem. This analogy can be misleading:
the classical lift is formulated relative to an externally
imposed flow, whereas here \(u_{\rm nonloc}\) is generated
by the same vortex configuration, after its local contribution
has been separated.

\subsubsection{Local induction and effective line tension}

We now invoke the standard local-induction approximation
\cite{saffman_vortex_dynamics,majda} and represent the local
contribution by the length-dependent Hamiltonian
\[
H_{\rm loc}^{\rm LIA}[X]
:=\sum_\alpha\Gamma_\alpha\beta_\alpha\oint ds_\alpha,
\]
where the coefficients $\beta_\alpha$ are treated as constants
in the subsequent variation. Varying the contour length gives
\[
\begin{aligned}
\delta\oint ds_\alpha
&=\oint(\partial_{s_\alpha}X_\alpha)\cdot
 \partial_{s_\alpha}(\delta X_\alpha)\,ds_\alpha\\
&=\left[(\partial_{s_\alpha}X_\alpha)\cdot
 \delta X_\alpha\right]_{\rm boundary}
 -\oint(\partial_{s_\alpha}^2 X_\alpha)\cdot
 \delta X_\alpha\,ds_\alpha\\
&=-\oint(\partial_{s_\alpha}^2 X_\alpha)\cdot
 \delta X_\alpha\,ds_\alpha,
\end{aligned}
\]
where the boundary term vanishes for a closed contour. Consequently,
\[
\frac{\delta H_{\rm loc}^{\rm LIA}}
     {\delta X_\alpha(s_\alpha)}
=-\Gamma_\alpha\beta_\alpha
 \partial_{s_\alpha}^2X_\alpha.
\]

Replacing the local Hamiltonian by $H_{\rm loc}^{\rm LIA}$
in the local/nonlocal force balance
\eqref{eq:relative_velocity_local_force_balance} and expressing
that balance in arclength force densities gives
\[
\Gamma_\alpha(\partial_{s_\alpha}X_\alpha)\times
(\dot X_\alpha-u_{\rm nonloc})
=-\Gamma_\alpha\beta_\alpha
 \partial_{s_\alpha}^2X_\alpha,
\]
and hence
\[
(\partial_{s_\alpha}X_\alpha)\times
(\dot X_\alpha-u_{\rm nonloc})
=-\beta_\alpha\partial_{s_\alpha}^2X_\alpha.
\]
Taking the cross product of this equation with
$\partial_{s_\alpha}X_\alpha$ and using
$|\partial_{s_\alpha}X_\alpha|=1$,
$(\partial_{s_\alpha}X_\alpha)\cdot
(\partial_{s_\alpha}^2X_\alpha)=0$, and
$T\times(T\times V)=-V^\perp$ for unit tangent $T$,
we obtain
\[
(\dot X_\alpha-u_{\rm nonloc})^\perp
=\beta_\alpha(\partial_{s_\alpha}X_\alpha)\times
(\partial_{s_\alpha}^2X_\alpha).
\]
Thus the transverse local-induction velocity is
\begin{equation}
u_{\rm loc,LIA}^\perp
=\beta_\alpha(\partial_{s_\alpha}X_\alpha)\times
(\partial_{s_\alpha}^2X_\alpha).
\label{eq:local_induction_velocity}
\end{equation}
The curvature-dependent term on the right-hand side of the
Hamiltonian force balance has the form of an effective line
tension \cite{oswald_rheophysics}. The Magnus--Kutta--Joukowski
and effective line-tension interpretations thus follow from the
local/nonlocal decomposition of the vortex Hamiltonian, while
the binormal relation follows upon adopting local induction.

Having established the reduced vortex action and its
dynamical consequences, we now examine its covariance
under Galilean transformations. In particular, we
investigate whether Galilei invariance can be established
at the level of the complete variational action in
periodic spatial domains.

\section{Galilei covariance of the reduced vortex action}
\label{app:galilean}

The reduced vortex action derived in
Section~\ref{app:euler_derived_vortex_mechanics}
contains the Rasetti--Regge first-order term and
the regularized Biot--Savart interaction Hamiltonian.
Its Galilei-completed form also includes the coupling
of a spatially uniform velocity mode to the ordinary
Euclidean vortex impulse. Before examining Galilei
covariance in a periodic domain, we must establish
whether the structures entering the Euclidean action
descend consistently to that domain.

We therefore impose the cubic periodic identification
\begin{equation}
        T^3=(\mathbb R/L\mathbb Z)^3,
        \qquad
        x\equiv x+Ln \pmod{L\mathbb Z^3},
        \qquad
        n\in\mathbb Z^3 ,
        \label{eq:gal_cubic_torus}
\end{equation}
where $L$ is the period in each principal direction.  Continuous
translations remain exact symmetries, but translations differing by a
lattice vector represent the same transformation; the continuous
translation group is therefore $T^3$.  The cubic geometry does not
preserve arbitrary spatial rotations: only the discrete rotations that
map the cubic periodic cell onto itself remain symmetries.

The passage to the torus is therefore a symmetry-restricted realization
of the underlying Aristotelian space.  Time translations are unchanged,
spatial translations are quotiented from $\mathbb R^3$ to
$\mathbb R^3/L\mathbb Z^3$, and only those rotations preserving the
cubic lattice remain globally defined.  Thus every symmetry retained by
the periodic problem is inherited from the Aristotle group; the
periodic identification introduces no incompatible symmetry, but only
restricts its global realization.

The same descent must be checked for the structures entering the action.
The periodic interaction Hamiltonian is defined from the periodic
source--field reconstruction and depends on the relative vortex
geometry, whenever the corresponding periodic source problem is
solvable.  The Rasetti--Regge variational structure is likewise
compatible with the periodic identification within each fixed winding
sector: replacing a continuous Euclidean representation of a torus
filament by one displaced by a lattice vector changes the first-order
action only by a time-endpoint term and therefore leaves the
variational equations unchanged.  The
remaining quantity requiring separate attention is the ordinary
hydrodynamic impulse,
\begin{equation}
        I[X]
        =
        \frac12
        \sum_\alpha\Gamma_\alpha
        \int
        X_\alpha\times X_\alpha'\,d\sigma .
        \label{eq:gal_impulse}
\end{equation}
This is the Euclidean impulse used in the Galilei-completed vortex
action.

In ordinary Euclidean space this formula does not introduce a preferred
origin for a closed filament.  Under a translation $X_\alpha\mapsto
X_\alpha+a$,
\begin{equation}
        I_\alpha[X_\alpha+a]-I_\alpha[X_\alpha]
        =
        \frac{\Gamma_\alpha}{2}
        a\times\int X_\alpha'\,d\sigma,
        \label{eq:gal_euclidean_impulse_translation}
\end{equation}
and the integral vanishes for a closed Euclidean contour.  Thus the
ordinary Euclidean impulse is translation independent on the class of
closed filaments for which it is normally used.

The periodic case requires one additional distinction.  Choose any
point on a closed torus filament, follow the filament once continuously,
and record its position through neighbouring copies of the periodic cell
without resetting the coordinate when a boundary is crossed.  Denote
this continuous Euclidean representation by $\widetilde X_\alpha$.  On
return to the same physical point of the torus one may have arrived at
the corresponding point of another periodic cell, so that
\begin{equation}
        \widetilde X_\alpha(2\pi,t)
        -
        \widetilde X_\alpha(0,t)
        =
        Lw_\alpha,
        \qquad
        w_\alpha\in\mathbb Z^3 .
        \label{eq:gal_winding_general}
\end{equation}
The integer vector $w_\alpha$ is the winding vector: it records the net
number of periodic cells traversed in the three principal directions
during one complete circuit.  It is independent of which periodic cell
is chosen to represent the filament.  Boundary crossings by themselves
do not determine $w_\alpha$; only the net displacement after one
continuous traversal does.

Another equally valid Euclidean representation of the same torus
filament is obtained by translating the entire continuous contour by a
lattice vector,
\begin{equation}
        \widetilde X_\alpha^{(m)}
        =
        \widetilde X_\alpha+Lm_\alpha,
        \qquad
        m_\alpha\in\mathbb Z^3 .
        \label{eq:gal_image_representative}
\end{equation}
The winding vector is unchanged, but the Euclidean impulse changes by
\begin{align}
        I_\alpha[\widetilde X_\alpha^{(m)}]
        -I_\alpha[\widetilde X_\alpha]
        & =
        \frac{\Gamma_\alpha}{2}
        Lm_\alpha\times
        \int \widetilde X_\alpha'\,d\sigma
        \nonumber\\
        & =
        \frac{\Gamma_\alpha L^2}{2}
        m_\alpha\times w_\alpha .
        \label{eq:gal_impulse_representative_change}
\end{align}
Thus the winding itself is not ambiguous.  Rather, for
$w_\alpha\neq0$ the unchanged Euclidean impulse formula can assign
different values to equivalent periodic representations of the same
torus filament.  The difficulty therefore lies in carrying the
Euclidean translation momentum unchanged to a space with different
global identifications, not in the existence of wrapped vortex
filaments themselves.

A general vortex mechanics on $T^3$ could address this by constructing
the momentum or impulse appropriate to the torus.  That is a separate
extension and is not developed here.  In the present paper we instead
restrict the periodic realization of the Euclidean action to
\begin{equation}
        \boxed{
        w_\alpha=0,
        \qquad
        \alpha=1,\ldots,N .
        }
        \label{eq:gal_zero_winding}
\end{equation}
Then the continuous Euclidean representation closes after one circuit,
\begin{equation}
        \widetilde X_\alpha(2\pi,t)
        =
        \widetilde X_\alpha(0,t),
        \label{eq:gal_closed_representative}
\end{equation}
and Eq.~\eqref{eq:gal_impulse_representative_change} vanishes for every
lattice translation.  The ordinary Euclidean impulse is therefore
unambiguous in this sector, and the reduced action descends to a
well-defined periodic variational action, up to the ordinary endpoint
freedom of the first-order term.  In the zero-winding sector we
henceforth denote such a closed continuous Euclidean representative
simply by $X_\alpha$.  Equation~\eqref{eq:gal_zero_winding} does not
require a filament to remain inside one chosen copy of the periodic
cell; it requires only that the net displacement accumulated in one
complete continuous traversal vanish.

Having established the sector in which the present action is defined,
we now examine the Galilei boost.  Let
\begin{equation}
        t'=t,
        \qquad
        x'=x-Vt ,
        \label{eq:gal_boost_coordinates}
\end{equation}
where $V$ is constant.  At every fixed time this is a translation of
$T^3$.

\medskip

\noindent{\bf Theorem.}
In the periodic action sector defined by
Eq.~\eqref{eq:gal_zero_winding}, write
\begin{equation}
        u_{\rm full}
        =
        u_\epsilon+U_0,
        \qquad
        u_\epsilon
        =
        \nabla\times A_\epsilon,
        \label{eq:gal_full_velocity}
\end{equation}
where $U_0(t)$ is the prescribed spatially uniform velocity mode, and
let
\begin{equation}
        S_{\rm fil}[X;U_0]
        =
        S_{\rm RR}[X]
        -
        \int H_\epsilon[X] \,dt
        -
        \int U_0\cdot I[X(t)] \,dt
        \label{eq:gal_completed_action}
\end{equation}
be the completed reduced vortex action.  Under
\begin{equation}
        X_\alpha^V(\sigma,t)
        =
        X_\alpha(\sigma,t)-Vt,
        \qquad
        U_0^V(t)
        =
        U_0(t)-V ,
        \label{eq:gal_boost_fields}
\end{equation}
the action changes only by an endpoint term,
\begin{equation}
        S_{\rm fil}[X^V;U_0^V]
        -
        S_{\rm fil}[X;U_0]
        =
        \frac13
        \left[
        t\,V\cdot I[X(t)]
        \right]_{t_0}^{t_1}.
        \label{eq:gal_action_transformation}
\end{equation}
Hence the periodic reduced action is Galilei quasi-invariant and its
variational equations are Galilei invariant.

\medskip

\noindent{\bf Proof.}

\paragraph{Step 1: periodic solvability and invariance of the
interaction Hamiltonian.}

From Eq.~\eqref{eq:gal_zero_winding},
\begin{equation}
        \int X_\alpha'(\sigma,t)\,d\sigma
        =
        X_\alpha(2\pi,t)-X_\alpha(0,t)
        =
        0 .
        \label{eq:gal_closed_integral}
\end{equation}
With a translation-invariant regularization kernel
normalized on the periodic cell,
\begin{equation}
        \int_{T^3}\zeta_\epsilon(x)\,dV=1 ,
        \label{eq:gal_kernel_normalization}
\end{equation}
the integrated regularized vorticity is
\begin{equation}
        \int_{T^3}\omega_\epsilon^i\,dV
        =
        \sum_\alpha\Gamma_\alpha
        \int X_\alpha^{\prime i}\,d\sigma
        =
        0 .
        \label{eq:gal_source_solvability}
\end{equation}
Thus the regularized vorticity satisfies the solvability
condition for the periodic vector-potential problem
\begin{equation}
        -\Delta A_{\epsilon,i}
        =
        \omega_\epsilon^i,
        \qquad
        \partial_i A_{\epsilon,i}=0,
        \qquad
        \int_{T^3}A_{\epsilon,i}\,dV=0 .
        \label{eq:gal_mediator_equation}
\end{equation}

At corresponding points $x'=x-Vt$ and
$X_\alpha^V=X_\alpha-Vt$, the argument of the
translation-invariant regularization kernel is unchanged,
and $X_\alpha^{V\prime}=X_\alpha'$. Therefore
\begin{equation}
        \omega_\epsilon^{V,i}(t',x')
        =
        \omega_\epsilon^i(t,x).
        \label{eq:gal_vorticity_source_transform}
\end{equation}
Equation~\eqref{eq:gal_mediator_equation}
is unchanged in form, and its zero-mean periodic
solution is unique. Hence
\begin{equation}
        A_{\epsilon,i}^V(t',x')
        =
        A_{\epsilon,i}(t,x),
        \qquad
        u_\epsilon^V(t',x')
        =
        u_\epsilon(t,x).
        \label{eq:gal_field_transform}
\end{equation}
The one-filter interaction Hamiltonian in
Eq.~\eqref{eq:regularized_biot_savart_hamiltonian}
depends only on the tangent vectors and pairwise
separations of the vortex contours. These quantities
are unchanged under a common spatial translation,
and therefore
\begin{equation}
        H_\epsilon[X^V]
        =
        H_\epsilon[X].
        \label{eq:gal_hamiltonian_invariance}
\end{equation}

\paragraph{Step 2: transformation of the Rasetti--Regge term.}

With the orientation convention adopted for the
reduced vortex action,
\begin{equation}
        S_{\rm RR}[X]
        =
        \sum_\alpha \frac{\Gamma_\alpha}{3}
        \int
        X_\alpha\cdot
        \left(
        X_\alpha'\times\dot X_\alpha
        \right)
        \,d\sigma\,dt .
        \label{eq:gal_rr_action}
\end{equation}
Consider first a time-dependent spatial translation
\begin{equation}
        X_\alpha^a(\sigma,t)
        =
        X_\alpha(\sigma,t)+a(t).
        \label{eq:gal_translation}
\end{equation}
Then
\begin{equation}
        \partial_\sigma X_\alpha^a=X_\alpha',
        \qquad
        \partial_tX_\alpha^a=\dot X_\alpha+\dot a ,
\end{equation}
and direct expansion gives
\begin{align}
&S_{\rm RR}[X^a]-S_{\rm RR}[X]
\nonumber\\
&=
\sum_\alpha \frac{\Gamma_\alpha}{3}
\int
\left[
X_\alpha\cdot(X_\alpha'\times\dot a)
+
a\cdot(X_\alpha'\times\dot X_\alpha)
+
a\cdot(X_\alpha'\times\dot a)
\right]
\,d\sigma\,dt .
\label{eq:gal_rr_translation_expansion}
\end{align}
The last term vanishes by Eq.~\eqref{eq:gal_closed_integral}.  The first
term gives
\begin{align}
\sum_\alpha\Gamma_\alpha
\int
X_\alpha\cdot(X_\alpha'\times\dot a)\,d\sigma
&=
\sum_\alpha\Gamma_\alpha
\int
\dot a\cdot(X_\alpha\times X_\alpha')\,d\sigma
\nonumber\\
&=
2\dot a\cdot I .
\label{eq:gal_rr_first_term}
\end{align}
Differentiating Eq.~\eqref{eq:gal_impulse} and integrating by parts
around the closed contours gives
\begin{equation}
        \dot I
        =
        -\sum_\alpha\Gamma_\alpha
        \int
        X_\alpha'\times\dot X_\alpha\,d\sigma ,
        \label{eq:gal_impulse_derivative}
\end{equation}
so that
\begin{equation}
        \sum_\alpha\Gamma_\alpha
        \int
        a\cdot(X_\alpha'\times\dot X_\alpha)\,d\sigma
        =
        -a\cdot\dot I .
        \label{eq:gal_rr_second_term}
\end{equation}
Therefore
\begin{equation}
        S_{\rm RR}[X^a]-S_{\rm RR}[X]
        =
        \frac13
        \int
        \left(
        2\dot a\cdot I-a\cdot\dot I
        \right)\,dt .
        \label{eq:gal_rr_translation}
\end{equation}
Using
\begin{equation}
        2\dot a\cdot I-a\cdot\dot I
        =
        3\dot a\cdot I
        -
        \frac{d}{dt}(a\cdot I),
\end{equation}
we obtain
\begin{equation}
        S_{\rm RR}[X^a]-S_{\rm RR}[X]
        =
        \int\dot a\cdot I\,dt
        -
        \frac13
        \left[
        a\cdot I
        \right]_{t_0}^{t_1}.
        \label{eq:gal_rr_translation_final}
\end{equation}
For a Galilei boost, $a(t)=-Vt$, and hence
\begin{equation}
        S_{\rm RR}[X^V]-S_{\rm RR}[X]
        =
        -\int V\cdot I[X(t)]\,dt
        +
        \frac13
        \left[
        t\,V\cdot I[X(t)]
        \right]_{t_0}^{t_1}.
        \label{eq:gal_rr_boost}
\end{equation}

\paragraph{Step 3: transformation of the uniform-velocity
coupling.}

The impulse is invariant under spatial translations in the zero-winding
sector.  Indeed,
\begin{equation}
        I[X^a]
        =
        I[X]
        +
        \frac12
        \sum_\alpha\Gamma_\alpha\,
        a\times\int X_\alpha'\,d\sigma
        =
        I[X],
        \label{eq:gal_impulse_translation_invariance}
\end{equation}
by Eq.~\eqref{eq:gal_closed_integral}.  Thus
\begin{equation}
        I[X^V]=I[X].
        \label{eq:gal_impulse_boost_invariance}
\end{equation}
Since $U_0^V=U_0-V$,
\begin{align}
-\int U_0^V\cdot I[X^V] \,dt
&=
-\int (U_0-V)\cdot I[X] \,dt
\nonumber\\
&=
-\int U_0\cdot I[X] \,dt
+
\int V\cdot I[X] \,dt .
\label{eq:gal_impulse_coupling_transform}
\end{align}
The last term cancels the non-endpoint contribution in
Eq.~\eqref{eq:gal_rr_boost}.

\paragraph{Step 4: quasi-invariance of the completed action.}

Combining Eqs.~\eqref{eq:gal_hamiltonian_invariance},
\eqref{eq:gal_rr_boost}, and
\eqref{eq:gal_impulse_coupling_transform} gives
Eq.~\eqref{eq:gal_action_transformation}.  Since the remaining term
depends only on endpoint data, the fixed-endpoint variations defining
the vortex dynamics satisfy
\begin{equation}
        \delta\!\left\{
        \frac13
        \left[
        t\,V\cdot I[X(t)]
        \right]_{t_0}^{t_1}
        \right\}
        =0 .
        \label{eq:gal_endpoint_variation}
\end{equation}
It therefore does not modify the variational equations.  The completed
reduced vortex action is Galilei quasi-invariant, while the resulting
vortex dynamics are Galilei invariant.
\hfill\(\square\)

\medskip

\noindent{\bf Remarks.}

\paragraph{1. Consistency with the vortex equations.}
The Galilei invariance established variationally above is seen directly
in the resulting vortex equation through the relative velocity
\begin{equation}
        \dot X_\alpha
        -
        u_\epsilon(X_\alpha)
        -
        U_0 .
        \label{eq:gal_relative_velocity}
\end{equation}
Under the boost,
\begin{equation}
        \dot X_\alpha^V=\dot X_\alpha-V,
        \qquad
        u_\epsilon^V(X_\alpha^V)=u_\epsilon(X_\alpha),
        \qquad
        U_0^V=U_0-V ,
\end{equation}
and therefore
\begin{equation}
        \dot X_\alpha^V
        -u_\epsilon^V(X_\alpha^V)-U_0^V
        =
        \dot X_\alpha-u_\epsilon(X_\alpha)-U_0 .
        \label{eq:gal_relative_velocity_transform}
\end{equation}
This is a direct consistency check of the Galilei invariance obtained
from the action.

\paragraph{2. Action admissibility and periodic
source--field solvability are distinct.}
The zero-winding condition
Eq.~\eqref{eq:gal_zero_winding} is adopted here so that
the ordinary Euclidean impulse, and hence the present
global form of the periodic action, is unambiguous.
It should not be confused with the weaker condition
required merely to solve the periodic vector-potential
equation for a general vortex source.

For a general periodic filament configuration,
Eq.~\eqref{eq:gal_winding_general} gives
\begin{equation}
        \int_{T^3}\omega_\epsilon^i\,dV
        =
        L\sum_\alpha\Gamma_\alpha w_\alpha^i .
        \label{eq:gal_integrated_source_general}
\end{equation}
The complete regularized vorticity can satisfy
\begin{equation}
        -\Delta A_{\epsilon,i}
        =
        \omega_\epsilon^i
        \label{eq:gal_complete_periodic_mediator}
\end{equation}
with a globally periodic vector potential only if its
zero-wave-number component vanishes. Integrating over
the periodic cell gives
\begin{equation}
        \boxed{
        \sum_\alpha\Gamma_\alpha w_\alpha=0 .
        }
        \label{eq:gal_general_solvability}
\end{equation}
This is a condition on the periodic vector-potential
reconstruction. It is weaker than
Eq.~\eqref{eq:gal_zero_winding}: circulation-weighted
windings can cancel even though individual filaments
have nonzero winding. In the action sector used in this
paper, Eq.~\eqref{eq:gal_zero_winding} implies
Eq.~\eqref{eq:gal_general_solvability} automatically.

The distinction is therefore between a periodic vortex
source that is elliptically solvable and a vortex
configuration that belongs to the present periodic
realization of the Euclidean Galilei-completed action.
The former does not by itself imply the latter.

\paragraph{3. Vorticity zero mode and the reconstructed velocity.}
Within the action sector
Eq.~\eqref{eq:gal_zero_winding}, the regularized vorticity has zero
spatial mean,
\begin{equation}
        \overline\omega_\epsilon
        \equiv
        \frac{1}{|T^3|}
        \int_{T^3}\omega_\epsilon\,dV
        =0 .
        \label{eq:gal_zero_mean_vorticity}
\end{equation}
The regularized vorticity therefore contains no
zero-wave-number component. With the zero-mean
periodic solution $A_\epsilon$ of
Eq.~\eqref{eq:gal_mediator_equation},
the reconstructed vorticity-bearing velocity also
contains only nonzero Fourier modes and hence
\begin{equation}
        \overline u_\epsilon
        \equiv
        \frac{1}{|T^3|}
        \int_{T^3}u_\epsilon\,dV
        =0 .
        \label{eq:gal_zero_mean_velocity}
\end{equation}
The vorticity does not determine a spatially uniform velocity, because
such a velocity has vanishing curl.  The full velocity is therefore
\begin{equation}
        u_{\rm full}(x,t)
        =
        U_0(t)+u_\epsilon(x,t),
        \qquad
        \overline u_{\rm full}=U_0 .
        \label{eq:gal_mean_fluctuation_velocity}
\end{equation}
Thus the periodic vortex formulation yields, within its admissible action
sector, the familiar decomposition into a uniform mean velocity and a
zero-mean vorticity-bearing fluctuation.  The torus is continuously
translation invariant, whereas its rotational symmetry is restricted to
the cubic lattice group.

The zero spatial mean of $u_\epsilon$ does not imply vanishing vortex
impulse.  The former is a statement about the zero Fourier mode of the
velocity, whereas $I[X]$ is a first spatial moment of the vortex
configuration.  Likewise,
\begin{equation}
        \int_{T^3}u_\epsilon\,dV=0
        \qquad\hbox{does not imply}\qquad
        \int
        u_\epsilon(X_\alpha(\sigma,t),t)\,d\sigma=0 .
        \label{eq:gal_volume_vs_contour_average}
\end{equation}
A homogeneous periodic realization can therefore have zero mean
fluctuation velocity while retaining nonzero vortex impulse and coherent
vortex translation.

A periodic vorticity field outside the present action sector may, as a
matter of periodicity alone, possess a nonzero constant mean vorticity.
Such a mean is compatible with periodicity of the vorticity field but
cannot be realized as the curl of a globally periodic velocity.  This is
another way of seeing why the solvability condition
Eq.~\eqref{eq:gal_general_solvability} is required for a complete
periodic velocity reconstruction.

\paragraph{4. Scope of the zero-winding restriction.}
The restriction
Eq.~\eqref{eq:gal_zero_winding} belongs to the present toroidal
realization of the Euclidean Galilei-completed vortex action.  It is not
a statement that the torus is a pathological space or that wrapped
vortex filaments are intrinsically inadmissible.  It states only that
the Euclidean impulse used in the present action does not provide a
single-valued torus momentum in nonzero-winding sectors.  A general
vortex mechanics on $T^3$ would require the corresponding torus-specific
momentum construction.

For smooth evolution in which the connectivity of each filament is
preserved, its winding vector remains in the same integer sector.  A
topology-changing event such as reconnection can, in principle, create
new closed components whose individual winding vectors differ from those
of the parent filaments; reconnection need not generate nonzero winding,
but it removes the topological obstruction to such a change.  The
present calculations do not include reconnections, so initially
zero-winding filaments remain in the sector
Eq.~\eqref{eq:gal_zero_winding} throughout those calculations.

More generally, the zero-winding restriction can be made automatic for
localized vortex dynamics by choosing the periodic cell sufficiently
large that the complete vortex configuration remains inside the
interior of one periodic cell throughout its evolution, including any
reconnections and the formation of new loops, if such dynamics were
later introduced.  If the configuration does not traverse the
identified faces, every closed filament necessarily has zero winding.  This observation
cannot remove nonzero winding from configurations that intrinsically
traverse a periodic direction.  A straight filament passing through
opposite faces of the cell has nonzero winding for every value of $L$.
For this reason, standard periodic configurations involving parallel or
antiparallel straight filaments lie outside the descriptive scope of the
present theory, because the Euclidean impulse is not unambiguously
defined for those wrapped filaments and hence the present
Galilei-completed action is not well defined on those configurations.

Finally, the restriction is specific to this periodic realization, not
to the underlying Euclidean vortex action.  Other spatial domains
require the Green functions, boundary conditions, and global momentum
variables appropriate to their geometry.  In particular, the lattice
ambiguity in Eq.~\eqref{eq:gal_impulse_representative_change} is absent
in unbounded Euclidean space, where the ordinary impulse is defined on
closed Euclidean vortex configurations in its usual form.

Having established the Galilei covariance of the
reduced vortex action and clarified its domain of
applicability, we now investigate how collections
of interacting line vortices give rise to continuum
vortex tubes, and how their regularized dynamical
interactions and circulation topology are represented
in the continuum description.

\section{From line-vortex dynamics to continuum vortex tubes:
effective interactions and inherited circulation topology}
\label{app:cohomology}

The purpose of this section is to investigate how
finite-core continuum Euler vortex tubes can be
constructed from assemblies of circulation-carrying
line vortices, and to identify their inherited
circulation topology. In this way, we extend the
applicability of the theory from core-unresolved
Schr\"odinger vortex defects and idealized singular
Euler filaments to the coherent continuum vortex-tube
structures encountered in Navier--Stokes turbulence.
We construct continuum vortex tubes as weak limits
of increasingly refined assemblies of coherently
oriented line vortices with fixed total circulation,
and establish the compatibility of this construction
with the fixed-kernel regularization of their
dynamical interactions. We then relate the
phase-winding circulation of Schr\"odinger vortices
to the homology--cohomology description of Euler
line vortices, and establish that the resulting
continuum tubes inherit this circulation topology.

\subsection{Continuum vortex tubes from line-vortex sources}
\label{app:tube_construction}

\paragraph{Tubular configuration and transverse circulation.}
Consider a constructed family of closed line-vortex configurations
admitting a common tubular representation.  Choose a smooth closed
reference curve \(C(s)\) of length \(L_C\), parametrized by arclength
\(s\in I=[0,L_C]\), with
\[
        C(0)=C(L_C),\qquad \tau(s)=C'(s).
\]
Let \(\{e_1(s),e_2(s)\}\) be a smooth periodic orthonormal frame in the
normal plane to \(C\).  The reference curve describes the tube geometry;
it may, but need not, coincide with one of the line vortices.

For a refinement indexed by \(n=1,2,\ldots\), the line vortices are
represented by
\begin{equation}
        X_\alpha^{(n)}(s)
        =C(s)+a(s)y_\alpha^{A,(n)}(s)e_A(s),
        \qquad \alpha\in\mathcal C_n ,
        \label{eq:app_tube_lines}
\end{equation}
where \(a(s)>0\) is the transverse scale and
\(y_\alpha^{A,(n)}(s)\) are dimensionless transverse coordinates.  Each
\(X_\alpha^{(n)}\) is smooth and closed, with
\(X_\alpha^{(n)}(0)=X_\alpha^{(n)}(L_C)\).  The parameter \(s\) is
arclength along \(C\), not necessarily along the individual line
vortices.  Their transverse positions remain within a fixed bounded
cross-sectional region throughout the refinement.

Each line vortex carries a constant circulation
\(\Gamma_\alpha^{(n)}\).  We choose a common orientation and fix the
total circulation,
\begin{equation}
        \sum_{\alpha\in\mathcal C_n}\Gamma_\alpha^{(n)}
        =\Gamma_c,
        \label{eq:app_total_circulation}
\end{equation}
with
\begin{equation}
        \Gamma_c>0,\qquad
        \Gamma_\alpha^{(n)}\geq0\quad\text{for all }\alpha,n.
        \label{eq:app_coherent_orientation}
\end{equation}
The normalized transverse circulation measure is
\begin{equation}
        d\nu_s^{(n)}(y)
        =\frac{1}{\Gamma_c}
        \sum_{\alpha\in\mathcal C_n}\Gamma_\alpha^{(n)}
        \delta^{(2)}\!\left(y-y_\alpha^{(n)}(s)\right)d^2y.
        \label{eq:app_discrete_measure}
\end{equation}

We choose the refinement so that this discrete distribution converges
weakly to a prescribed smooth transverse circulation density
\(\rho_s(y)\):
\begin{equation}
        d\nu_s^{(n)}\xrightarrow[n\to\infty]{\rm weak}
        \rho_s(y)d^2y,
        \label{eq:app_transverse_limit}
\end{equation}
where \(\rho_s\) has support in the same bounded transverse region and
\begin{equation}
        \rho_s(y)\geq0,\qquad
        \int_{\mathbb R^2}\rho_s(y)\,d^2y=1.
        \label{eq:app_density_normalization}
\end{equation}
Here weak convergence means that, for every smooth test function
\(f(s,y)\),
\begin{equation}
\begin{split}
        \lim_{n\to\infty}\int_I ds\,
        \frac{1}{\Gamma_c}\sum_{\alpha\in\mathcal C_n}
        \Gamma_\alpha^{(n)}
        f\!\left(s,y_\alpha^{(n)}(s)\right)
        &=\int_I ds\int_{\mathbb R^2}
        f(s,y)\rho_s(y)\,d^2y .
\end{split}
        \label{eq:app_measure_weak_limit}
\end{equation}

\paragraph{Exact vorticity currents and their continuum limit.}
The exact vorticity current of the \(n\)th line-vortex configuration is
\begin{equation}
        \omega^{(n)}(x)
        =\sum_{\alpha\in\mathcal C_n}\Gamma_\alpha^{(n)}
        \int_I\frac{dX_\alpha^{(n)}}{ds}
        \delta^{(3)}\!\left(x-X_\alpha^{(n)}(s)\right)ds .
        \label{eq:app_discrete_current}
\end{equation}
For a smooth test vector field \(\varphi(x)\),
\(\langle\omega,\varphi\rangle\) denotes the action of the current
\(\omega\) on \(\varphi\).  For an ordinary vorticity field, this is
\(\int \omega(x)\cdot\varphi(x)\,d^3x\); for Eq.~\eqref{eq:app_discrete_current}
it is the corresponding circulation-weighted integral along the line
vortices.

We construct the refinement with uniformly bounded
circulation-weighted total length,
\[
        \sup_n\sum_{\alpha\in\mathcal C_n}\Gamma_\alpha^{(n)}
        \int_I\left|\frac{dX_\alpha^{(n)}}{ds}\right|ds<\infty,
\]
and choose the sequence so that its exact currents converge weakly to a
definite continuum current \(\omega_c\):
\begin{equation}
        \omega^{(n)}\xrightarrow[n\to\infty]{\rm weak}\omega_c.
        \label{eq:app_exact_current_limit}
\end{equation}

Using the same fixed smooth, normalized, even interaction kernel
\(\zeta_\epsilon\) introduced in Subsection~\ref{app:euler_derived_hamiltonian}, define
\begin{equation}
        \omega_\epsilon^{(n)}=\zeta_\epsilon*\omega^{(n)},
        \label{eq:app_regularized_discrete_current}
\end{equation}
and
\begin{equation}
        \omega_{\epsilon,c}=\zeta_\epsilon*\omega_c.
        \label{eq:app_exact_regularized_current}
\end{equation}

\paragraph{Slender-tube representation.}
For a slender-tube approximation, suppose in addition
that the transverse
scale and organization vary on a longitudinal scale \(\ell_g\).  Set
\begin{equation}
        a_*=\sup_{s\in I}a(s),\qquad
        \delta=\frac{a_*}{\ell_g}\ll1.
        \label{eq:app_tube_slender}
\end{equation}
With bounded transverse coordinates, assume uniformly in \(n,\alpha\)
that
\[
        |a'(s)|=O(a_*/\ell_g),\qquad
        |e_A'(s)|=O(\ell_g^{-1}),\qquad
        \left|\frac{dy_\alpha^{A,(n)}}{ds}\right|=O(\ell_g^{-1}).
\]
Differentiating Eq.~\eqref{eq:app_tube_lines} then yields
\begin{equation}
        \frac{dX_\alpha^{(n)}}{ds}=\tau(s)+O(\delta),
        \label{eq:app_tube_tangent}
\end{equation}
uniformly over the refinement.  Retaining the full line-vortex
positions and replacing their tangents to this order by \(\tau(s)\),
we introduce the leading slender current
\begin{equation}
\begin{split}
        \omega_c^{(0)}(x)
        &=\Gamma_c\int_I ds\int_{\mathbb R^2}d^2y\,
          \rho_s(y)\tau(s)
        \\
        &\quad\times\delta^{(3)}\!\left[
          x-C(s)-a(s)y^Ae_A(s)\right].
\end{split}
        \label{eq:app_continuum_current}
\end{equation}

\medskip
\noindent{\it Lemma (Continuum vortex tube from constructed line-vortex configurations).}
Under the preceding construction, the exact vorticity currents of the
closed line-vortex configurations and their continuum limit are
solenoidal:
\begin{equation}
        \nabla\!\cdot\omega^{(n)}=0,
        \label{eq:app_discrete_solenoidal}
\end{equation}
\begin{equation}
        \nabla\!\cdot\omega_c=0.
        \label{eq:app_continuum_solenoidal}
\end{equation}
Fixed-kernel regularization commutes with the continuum refinement:
\begin{equation}
        \omega_\epsilon^{(n)}
        \xrightarrow[n\to\infty]{\rm weak}\omega_{\epsilon,c}.
        \label{eq:app_regularization_commutes}
\end{equation}
The explicit slender current approximates the exact continuum current
in the weak sense: for every fixed smooth test vector field \(\varphi\),
\begin{equation}
        \left|\left\langle\omega_c-\omega_c^{(0)},
        \varphi\right\rangle\right|=O(\delta),
        \label{eq:app_current_limit}
\end{equation}
with the corresponding regularized approximation
\begin{equation}
        \omega_{\epsilon,c}
        =\zeta_\epsilon*\omega_c^{(0)}+O(\delta)
        \qquad\text{in the weak sense}.
        \label{eq:app_regularized_slender_current}
\end{equation}

\noindent\emph{Proof.} Let $\chi(x)$ be a smooth scalar test function. The definition of the
exact vorticity current of the line-vortex configuration gives
\begin{equation}
\begin{split}
\left\langle\nabla\cdot\omega^{(n)},\chi\right\rangle
&=-\sum_{\alpha\in\mathcal C_n}\Gamma_\alpha^{(n)}
\int_I\nabla\chi\!\left(X_\alpha^{(n)}(s)\right)
\cdot\frac{dX_\alpha^{(n)}}{ds}\,ds
\\[4pt]
&=-\sum_{\alpha\in\mathcal C_n}\Gamma_\alpha^{(n)}
\int_I\frac{d}{ds}\chi\!\left(X_\alpha^{(n)}(s)\right)\,ds
\\[4pt]
&=0,
\end{split}
\end{equation}
because every line vortex is closed and carries a constant circulation.
Thus $\nabla\cdot\omega^{(n)}=0$ in the sense of distributions. By the
prescribed weak convergence of the exact currents, for every smooth scalar
test function $\chi$ we have
\begin{equation}
\begin{split}
\left\langle\nabla\cdot\omega_c,\chi\right\rangle
&=-\left\langle\omega_c,\nabla\chi\right\rangle
\\[3pt]
&=-\lim_{n\to\infty}
\left\langle\omega^{(n)},\nabla\chi\right\rangle
\\[3pt]
&=\lim_{n\to\infty}
\left\langle\nabla\cdot\omega^{(n)},\chi\right\rangle
=0.
\end{split}
\end{equation}
Hence $\nabla\cdot\omega_c=0$ in the sense of distributions.

Next, for $\widetilde\zeta_\epsilon(x)=\zeta_\epsilon(-x)$ and every
smooth test vector field $\varphi$,
\begin{equation}
\begin{split}
\left\langle\zeta_\epsilon*\omega^{(n)},\varphi\right\rangle
&=\left\langle\omega^{(n)},\widetilde\zeta_\epsilon*\varphi\right\rangle
\\[4pt]
&\xrightarrow[n\to\infty]{}
\left\langle\omega_c,\widetilde\zeta_\epsilon*\varphi\right\rangle
\\[4pt]
&=\left\langle\zeta_\epsilon*\omega_c,\varphi\right\rangle.
\end{split}
\end{equation}
This proves that fixed-kernel regularization commutes with the
continuum refinement.

Finally, we derive the slender approximation. From the definition of
the exact discrete current,
\begin{equation}
\left\langle\omega^{(n)},\varphi\right\rangle
=\sum_{\alpha\in\mathcal C_n}\Gamma_\alpha^{(n)}
\int_I
\varphi\!\left(X_\alpha^{(n)}(s)\right)
\cdot\frac{dX_\alpha^{(n)}}{ds}\,ds.
\end{equation}
Define
\begin{equation*}
f(s,y)=\varphi\!\left(C(s)+a(s)y^Ae_A(s)\right)\cdot\tau(s).
\end{equation*}
By the definition of the transverse circulation measure,
\begin{equation}
\begin{split}
&\Gamma_c\int_I ds\int_{\mathbb R^2}
 f(s,y)\,d\nu_s^{(n)}(y)\\
&\qquad=\sum_{\alpha\in\mathcal C_n}\Gamma_\alpha^{(n)}
\int_I\varphi\!\left(X_\alpha^{(n)}(s)\right)
\cdot\tau(s)\,ds.
\end{split}
\end{equation}
Subtracting this expression from the exact current pairing gives
\begin{widetext}
\begin{equation}
\begin{split}
&\left\langle\omega^{(n)},\varphi\right\rangle
-\Gamma_c\int_I ds\int_{\mathbb R^2}
 f(s,y)\,d\nu_s^{(n)}(y)
\\[3pt]
&\qquad=\sum_{\alpha\in\mathcal C_n}\Gamma_\alpha^{(n)}
\int_I\varphi\!\left(X_\alpha^{(n)}(s)\right)\cdot
\left(\frac{dX_\alpha^{(n)}}{ds}-\tau(s)\right)ds.
\end{split}
\end{equation}
\end{widetext}
The difference therefore comes entirely from replacing the tangents of
the individual line vortices by the tangent of the reference curve.
The uniform tangent estimate implies that there is a constant $K$,
independent of $n$ and of the slenderness parameter $\delta$, such that
\begin{equation}
\left|\frac{dX_\alpha^{(n)}}{ds}-\tau(s)\right|
\le K\delta
\qquad\text{for all }\alpha,n,s.
\end{equation}
Since the circulations are nonnegative, the triangle inequality and the
uniform tangent bound yield
\begin{widetext}
\begin{equation}
\begin{split}
&\left|\left\langle\omega^{(n)},\varphi\right\rangle
-\Gamma_c\int_I ds\int_{\mathbb R^2}
 f(s,y)\,d\nu_s^{(n)}(y)\right|
\\[3pt]
&\qquad\le
\sum_{\alpha\in\mathcal C_n}\Gamma_\alpha^{(n)}
\int_I\left|\varphi\!\left(X_\alpha^{(n)}(s)\right)\right|
\left|\frac{dX_\alpha^{(n)}}{ds}-\tau(s)\right|ds
\\[3pt]
&\qquad\le K\delta\,\|\varphi\|_\infty
\sum_{\alpha\in\mathcal C_n}\Gamma_\alpha^{(n)}\int_I ds
\\[3pt]
&\qquad= K\delta\,\Gamma_c L_C\,\|\varphi\|_\infty.
\end{split}
\end{equation}
\end{widetext}
Here the last equality uses
$\sum_{\alpha\in\mathcal C_n}\Gamma_\alpha^{(n)}=\Gamma_c$
and $\int_I ds=L_C$.

The first term on the left converges to
$\langle\omega_c,\varphi\rangle$ by the prescribed weak limit of the
exact currents. The second converges by the prescribed weak limit of the
transverse circulation measures:
\begin{equation}
\begin{split}
&\lim_{n\to\infty}\Gamma_c\int_I ds\int_{\mathbb R^2}
 f(s,y)\,d\nu_s^{(n)}(y)
\\[3pt]
&\quad=\Gamma_c\int_I ds\int_{\mathbb R^2}
 f(s,y)\rho_s(y)\,d^2y
=\left\langle\omega_c^{(0)},\varphi\right\rangle.
\end{split}
\end{equation}
Passing to the limit in the preceding inequality gives
\begin{equation}
\left|\left\langle\omega_c-\omega_c^{(0)},\varphi\right\rangle\right|
\le K\delta\,\Gamma_c L_C\,\|\varphi\|_\infty,
\end{equation}
which proves the claimed $O(\delta)$ weak estimate.

Finally, for the same fixed kernel, the convolution identity and this
estimate give
\begin{equation}
\begin{split}
&\left|\left\langle\omega_{\epsilon,c}
-\zeta_\epsilon*\omega_c^{(0)},\varphi\right\rangle\right|
\\[3pt]
&\quad=\left|\left\langle\omega_c-\omega_c^{(0)},
\widetilde\zeta_\epsilon*\varphi\right\rangle\right|
\\[3pt]
&\quad\le K\delta\,\Gamma_c L_C\,
\|\zeta_\epsilon\|_{L^1}\,\|\varphi\|_\infty.
\end{split}
\end{equation}
This proves the regularized $O(\delta)$ approximation and completes
the lemma.\hfill$\square$

\subsection{From homotopy defects to homology--cohomology circulation defects}
\label{app:circulation_topology}

As discussed in Section~\ref{app:euler_geometry}, incompressible Euler theory retains the
ordinary velocity-inertia sector and imposes the isochoric constraint,
whereas the Schr\"odinger-fluid description also includes the
density-gradient (Weizs\"acker) contribution to field inertia.
The elementary dynamical objects of our symplectic
theory are Euler line vortices. These provide
idealizations of core-unresolved Schr\"odinger vortices
and, through coherent assemblies, representations of
continuum Euler vortex tubes. We therefore identify
the circulation topology common to these three
vortex descriptions.

A resolved Schr\"odinger vortex carries the standard phase-winding
topology of a complex field.  Away from its zero set,
\begin{equation}
        \psi=|\psi|e^{i\theta},
        \qquad
        \widehat\psi={\psi\over|\psi|}\in S^1,
        \label{eq:top_phase_field}
\end{equation}
and the normalized phase defines a globally closed one-form on
$M_\psi=M\setminus\{\psi=0\}$,
\begin{equation}
        \alpha_\psi=-i\widehat\psi^{-1}d\widehat\psi,
        \qquad d\alpha_\psi=0 .
        \label{eq:top_phase_one_form}
\end{equation}
For a positively oriented meridional contour $C_\psi$ enclosing one
Schr\"odinger vortex, the phase map
$\widehat\psi|_{C_\psi}:C_\psi\simeq S^1\to S^1$ has the integer degree
\begin{equation}
        n(C_\psi)
        ={1\over2\pi}\oint_{C_\psi}\alpha_\psi
        =\deg(\widehat\psi|_{C_\psi})\in\mathbb Z .
        \label{eq:top_phase_winding}
\end{equation}
The integer classifies the homotopy of the phase map, not the spatial
contour.  Nonzero degree prevents the normalized phase from extending
continuously over a disk spanning $C_\psi$, and therefore requires a
zero of $\psi$ within that disk.  This is the standard homotopy-defect
characterization of a Schr\"odinger vortex.  The Weizs\"acker
contribution participates in its resolved core dynamics; in
Gross--Pitaevskii theory its balance with the nonlinear interaction
determines the healing length.

The same winding also has a homology--cohomology representation in the
vortex exterior: $[C_\psi]$ is a class of closed curves, and the closed
one-form $\alpha_\psi/(2\pi)$ represents a cohomology class.  Their
pairing is
\begin{equation}
        \left\langle
        \left[\frac{\alpha_\psi}{2\pi}\right],[C_\psi]
        \right\rangle
        ={1\over2\pi}\oint_{C_\psi}\alpha_\psi
        =n(C_\psi) .
        \label{eq:top_phase_pairing}
\end{equation}
The homotopy degree of the Schr\"odinger phase map and this
homology--cohomology pairing thus express the same topological charge.

At scales where the Schr\"odinger core is unresolved, the vortex can
be represented by its oriented line support and circulation,
\begin{equation}
        (L,\Gamma) .
        \label{eq:top_line_abstraction}
\end{equation}
For the conventional Schr\"odinger velocity one-form
$u_\psi^\flat=(\hbar/m_{\rm p})\alpha_\psi$, the circulation is
\begin{equation}
        \Gamma_\psi
        =\oint_{C_\psi}u_\psi^\flat
        ={2\pi\hbar\over m_{\rm p}}\,n(C_\psi) .
        \label{eq:top_phase_circulation}
\end{equation}
The corresponding Euler line-vortex representation carries this same
circulation $\Gamma_\psi$, while Euler line vortices in general may
have arbitrary prescribed real circulations.  The Schr\"odinger phase
map is no longer a field of the Euler line-vortex theory, but the
circulation remains.

In the zero-winding sector specified in
Section~\ref{app:galilean}, let
$L=X(S^1)$ denote a smooth closed Euler line vortex with globally
defined Euler velocity one-form $u^\flat$.  Its distributional vorticity
two-form $\Omega_L=du^\flat$ is supported on $L$.  Choose a
sufficiently small disk $D_\perp$ perpendicular to the local vortex
tangent and intersecting $L$ exactly once; its positively oriented
boundary $C_L=\partial D_\perp$ is a meridional contour.  The
circulation follows directly from distributional Stokes' theorem:
\begin{equation}
        \oint_{C_L}u^\flat
        =\int_{D_\perp}\Omega_L
        =\Gamma .
        \label{eq:top_line_circulation}
\end{equation}

This formula computes the circulation by integrating the vorticity over
a disk intersecting its source.  To identify the aspect of circulation
that does not depend on how the vortex core is represented, we now
characterize the same circulation entirely in the region outside the
vorticity support.  Define the vortex exterior
\begin{equation}
        M_L=M\setminus L .
        \label{eq:top_line_complement}
\end{equation}
Since $\Omega_L$ is supported on $L$, the velocity one-form is closed
on this exterior,
\begin{equation}
        du^\flat=0\qquad\text{on }M_L ,
        \label{eq:top_line_closed}
\end{equation}
yet $C_L\subset M_L$ still has the nonzero circulation
\eqref{eq:top_line_circulation}.  If $C_L$ bounded a surface contained
entirely in $M_L$, Stokes' theorem would give zero circulation,
contradicting $\Gamma\ne0$.  Thus $C_L$ defines a nontrivial class
$[C_L]$ in $H_1(M_L;\mathbb Z)$, the first homology group of the vortex
exterior with integer coefficients.  Correspondingly, $u^\flat$
defines a nontrivial class $[u^\flat]$ in
$H^1_{\mathrm{dR}}(M_L)$, its first de Rham cohomology group.  Their
natural pairing is
\begin{equation}
        \boxed{
        \left\langle[u^\flat],[C_L]\right\rangle
        =\oint_{C_L}u^\flat=\Gamma .}
        \label{eq:top_line_pairing}
\end{equation}
The circulation carried by the Euler line vortex therefore has a
topological characterization that is independent of the detailed
representation of its core.  This is the circulation structure shared
with the Schr\"odinger vortex and, as established in the next
subsection, inherited by continuum Euler vortex tubes.

\subsection{Inheritance of circulation topology by the continuum vortex tube}

In Subsection~\ref{app:tube_construction} we constructed a continuum Euler vortex tube from coherent
configurations of vortex loops.  Their exact vorticity currents
converge to the continuum current $\omega_c$, while the common
orientation and the fixed total circulation
$\sum_{\alpha\in\mathcal C_n}\Gamma_\alpha^{(n)}=\Gamma_c$ are built into
the construction.  The normalized transverse circulation density
$\rho_s$ describes the distribution of this circulation over the
resulting tube.

In Subsection~\ref{app:circulation_topology} we showed that an Euler line vortex has a topological
characterization through its circulation: in the exterior of the
vortex line, the Euler velocity one-form is closed but has a nonzero
period around a meridional contour.  Its homology--cohomology pairing
therefore identifies a circulation defect without requiring a
complex order parameter or a zero of a Schr\"odinger wave function.
The Schr\"odinger homotopy description and the Euler line-vortex
description express the corresponding circulation through different
geometrical representations.

We now combine these results to show that the continuum tube of Subsection~\ref{app:tube_construction}
retains the circulation topology carried by its constituent line
vortices.  Although the individual singular vortices are no longer
resolved in the continuum description, their collective circulation
defines a nontrivial pairing on the tube exterior.  This identifies
the coherent continuum Euler vortex tube as a \emph{topological
circulation defect}, whose topology is inherited from its constituent
line vortices.  This characterization requires neither a complex
order parameter nor a zero of a Schr\"odinger wave function.  It
completes the connection among the three vortex representations used
in the paper: resolved Schr\"odinger vortices, Euler line vortices,
and continuum Euler vortex tubes.

\medskip
\noindent{\bf Theorem (inheritance of circulation topology by the
continuum vortex tube).}
Consider the continuum tube constructed in Subsection~\ref{app:tube_construction}, with nonzero total
circulation $\Gamma_c$.  Let $\Omega_c=du^\flat$ be its vorticity
two-form and $u^\flat$ the corresponding Euler velocity one-form.
Define the vorticity support and its exterior by
\begin{equation}
        K=\operatorname{supp}\Omega_c,
        \qquad
        M_K=M\setminus K .
        \label{eq:top_continuum_exterior}
\end{equation}
Let $S\subset M$ be a disk transverse to the tube, containing its
complete local cross-section, and let $C=\partial S\subset M_K$ be
its positively oriented boundary.  Then $C$ represents a nontrivial
class in the first homology group of the exterior,
\begin{equation}
        [C]\neq0
        \qquad\text{in}\qquad
        H_1(M_K;\mathbb Z),
        \label{eq:top_continuum_homology}
\end{equation}
and the closed exterior velocity one-form represents a nontrivial
class in the first de Rham cohomology group,
\begin{equation}
        [u^\flat]\neq0
        \qquad\text{in}\qquad
        H^1_{\mathrm{dR}}(M_K).
        \label{eq:top_continuum_cohomology}
\end{equation}
Their natural pairing measures the circulation of the continuum tube,
$\langle[u^\flat],[C]\rangle=\Gamma_c$.

\medskip
\noindent{\it Proof.}
At the $n$th refinement, let $\Omega^{(n)}$ denote the distributional
vorticity two-form corresponding to the exact line-vortex current
$\omega^{(n)}$ of Subsection~\ref{app:tube_construction}.  The transverse disk $S$ intersects every
constituent line once, with the common positive orientation.
Consequently, its vorticity flux is
\begin{equation}
        \int_S\Omega^{(n)}
        =\sum_{\alpha\in\mathcal C_n}\Gamma_\alpha^{(n)}
        =\Gamma_c .
        \label{eq:top_discrete_bundle_flux}
\end{equation}
To justify the passage to the continuum flux, choose a smooth
one-form $\beta=\chi(y)\,ds/L_C$ supported in the tubular
neighbourhood, where the transverse cutoff $\chi$ equals unity
on the vortex supports. Since each constituent line traverses
the tube once with the prescribed orientation, its exact
vorticity current satisfies
\[
\int_M\Omega^{(n)}\wedge\beta
=\sum_{\alpha\in\mathcal C_n}\Gamma_\alpha^{(n)}
=\Gamma_c.
\]
Weak convergence of the exact currents therefore gives
$\int_M\Omega_c\wedge\beta=\Gamma_c$.
Moreover, $d\Omega_c=0$ and confinement of its support
to the tube imply that the transverse flux is independent
of $s$. The preceding integral thus determines the flux
through each complete cross-section, provided this flux
is well defined. Consequently,
\begin{equation}
        \int_S\Omega_c=\Gamma_c .
        \label{eq:top_continuum_flux}
\end{equation}
Stokes' theorem now gives
\begin{equation}
        \oint_Cu^\flat
        =\int_S\Omega_c
        =\Gamma_c\neq0 .
        \label{eq:top_continuum_stokes}
\end{equation}

Since $\Omega_c$ is supported in $K$, we have
\begin{equation}
        du^\flat=0
        \qquad\text{on }M_K .
        \label{eq:top_continuum_closed}
\end{equation}
The continuum vortex tube has a topological signature in its
exterior $M_K$.  The meridional contour $C$ bounds the transverse disk
$S$ in the full spatial domain $M$, but it cannot bound a surface lying
entirely in $M_K$, since Stokes' theorem would then require its
nonzero circulation to vanish.  The vortex core thus provides the
obstruction that makes $C$ a nontrivial homology class,
$[C]\neq0$ in $H_1(M_K;\mathbb Z)$.  Correspondingly, the Euler
velocity one-form $u^\flat$ is closed throughout $M_K$, since the
vorticity vanishes there, but it is not exact, because its circulation
around $C$ is nonzero.  It therefore represents a nontrivial
cohomology class, $[u^\flat]\neq0$ in
$H^1_{\mathrm{dR}}(M_K)$.  The cohomology class of the velocity
one-form thus detects the nontrivial homology class of the meridional
contour, with their natural pairing measuring the circulation:
\begin{equation}
        \boxed{
        \left\langle[u^\flat],[C]\right\rangle
        =\oint_Cu^\flat
        =\Gamma_c\neq0.}
        \label{eq:top_continuum_pairing}
\end{equation}
\hfill$\square$

\section{Concluding remarks}

In this work, we establish a continuous mathematical
development from the Aristotelian principle of persistent
numerical material identity to the dynamics and circulation
topology of continuum Euler vortex tubes. From this
ontological principle, together with the smooth-continuum
structure, we derive the material-redesignation group
$\mathrm{Diff}(B)$. Combining the resulting material-identity
symmetry with the variational principles of mechanics,
we develop the geometric mechanics of incompressible
Euler flow, derive the corresponding vortex-filament
action, and extend the resulting description to
continuum Euler vortex tubes constructed from assemblies
of line vortices, building upon earlier representations
of such tubes by bundles of Schr\"odinger vortices
\cite{adrianpof}. Within this unified development,
we also establish the Raychaudhuri-based completion
of the material field equations before Eulerian
reduction, the Galilei quasi-invariance of the reduced
vortex action in the admissible periodic sector,
and the inheritance of homology--cohomology circulation
topology by continuum vortex tubes.

The geometric and variational framework developed here
also suggests several directions for further research.
Its symmetry and action structures provide a possible
starting point for connecting vortex dynamics with
relativistic field theories, including the dynamics
of gravitating fluids. Its quantization could also
provide a framework for investigating genuinely quantum
vortex excitations in superfluids, associated with
fluctuations of the underlying quantum field rather
than with topological defects of the condensate mean
field. Its combination with statistical mechanics
may contribute to understanding coherent vortex
structures and their role in turbulence. Finally,
the explicit Hamiltonian and presymplectic formulations
provide a foundation for developing structure-preserving
numerical methods for vortex dynamics.



\end{document}